\documentclass[twocolumn,aps,prb,reprint,floatfix,
superscriptaddress
]{revtex4-1}
\usepackage[pdftex]{graphicx}
\usepackage{xcolor}
\usepackage[percent]{overpic}
\usepackage{amsmath,amssymb}
\usepackage{mathrsfs}
\usepackage[pdftex,
            colorlinks=true,
            citecolor=blue,
            linkcolor=blue]{hyperref}

\graphicspath{{./additinal_Fig/}{./fig/}}

\usepackage{braket}
\usepackage{times,multirow,amsfonts,bm,xspace,pifont}
\usepackage{soul}
\usepackage[normalem]{ulem}
\usepackage{comment}

\begin{document}
\newcommand{\rr}{{\bm r}}
\newcommand{\q}{{\bm q}}
\renewcommand{\k}{{\bm k}}
\newcommand*\wien    {\textsc{wien}2k\xspace}
\newcommand*\textred[1]{\textcolor{red}{#1}}
\newcommand*\textblue[1]{\textcolor{blue}{#1}}
\newcommand{\ki}[1]{{\color{red}\st{#1}}}
\newcommand{\sgn}{\mathrm{sgn}\,}
\newcommand{\tr}{\mathrm{tr}\,}
\newcommand{\Tr}{\mathrm{Tr}\,}
\newcommand{\GL}{{\mathrm{GL}}}
\newcommand{\talpha}{{\tilde{\alpha}}}
\newcommand{\tbeta}{{\tilde{\beta}}}
\newcommand{\mathN}{{\mathcal{N}}}
\newcommand{\mathQ}{{\mathcal{Q}}}
\newcommand{\bv}{{\bar{v}}}
\newcommand{\bj}{{\bar{j}}}

\newcommand{\YY}[1]{\textcolor{magenta}{#1}}
\newcommand{\KN}[1]{\textcolor{green}{#1}}
\newcommand*{\KNS}[1]{\textcolor{green}{\sout{#1}}}
\newcommand*\YYS[1]{\textcolor{magenta}{\sout{#1}}}
\newcommand{\RH}[1]{\textcolor{blue}{#1}}
\newcommand*{\RHS}[1]{\textcolor{blue}{\sout{#1}}}
\newcommand{\reply}[1]{\textcolor{red}{#1}}
\newcommand{\replyS}[1]{\textcolor{red}{\sout{#1}}}

\newcommand{\draftnote}[1]{\par\smallskip\noindent{\small\color{red}\textbf{Draft TODO:} #1}\par\smallskip}

\title{Parity mixing and enhancement of superconductivity by magnetic monopole order}

\author{Ryuji Hakuno}
\email[]{hakuno.ryuji.46v@st.kyoto-u.ac.jp}
\affiliation{Department of Physics, Graduate School of Science, Kyoto University, Kyoto 606-8502, Japan}
\author{Youichi Yanase}
\affiliation{Department of Physics, Graduate School of Science, Kyoto University, Kyoto 606-8502, Japan}
\date{\today}

\begin{abstract}
We investigate how odd-parity magnetic monopole order affects fluctuation-mediated superconductivity in a bilayer Rashba--Hubbard model. The model describes correlated Dirac electrons in nonsymmorphic crystalline systems. 
We calculate multipole susceptibilities 
within the random phase approximation and determine superconducting instabilities using the linearized Eliashberg equation. 
The magnetic monopole order breaks inversion and time-reversal symmetries while preserving their product, allowing even- and odd-parity pairing components to mix in a time-reversal-symmetry-breaking manner. The molecular field of magnetic monopole order suppresses uniform magnetic monopole fluctuations, but
it has a nontrivial effect on superconductivity depending on the dominant pairing symmetry. 
The superconducting instability is suppressed in the odd-parity-dominant pairing state, whereas it is enhanced over a finite range of the molecular field in the even-parity-dominant pairing state. 
Our analysis suggests that the latter unusual behavior originates from the reconstruction of Bloch wave functions, which favors intraband pairing and compensates for the suppression of the effective pairing interaction. 
We also calculate the superconducting spin susceptibility assuming a phenomenological mixed-parity gap function, motivated by recent experiments on CeRh$_{2}$As$_{2}$. The results are qualitatively consistent with the nuclear magnetic resonance experiments.
\end{abstract}
\maketitle
\raggedbottom

\section{Introduction}
\label{sec:introduction}
Magnetism and superconductivity have long been recognized as competing phenomena~\cite{machida1980Theory,bulaevskii1985Coexistence}.
Nevertheless, the coexistence of superconductivity with ferromagnetic\cite{saxena2000Superconductivity,aoki2001Coexistence,huy2007Superconductivity,aoki2019Reviewa} or antiferromagnetic\cite{sato2001Stronga,mito2003Coexistence,kenzelmann2008Coupled} order has been observed in various unconventional superconductors, including heavy-fermion compounds.
In this paper, we study superconductivity that coexists with the magnetic monopole order.

In locally noncentrosymmetric crystals, antiferromagnetically aligned magnetic moments on inversion-related sublattices can form odd-parity magnetic multipole order~\cite{watanabe2017,watanabe2018,hayami2018Classification,kusunose2022Generalization,watanabe2024Magnetica}.
This order breaks the spatial inversion symmetry $\mathcal{P}$ and the time-reversal symmetry $\mathcal{T}$ while preserving their product $\mathcal{PT}$.
Unlike conventional antiferromagnetic order that preserves time reversal combined with a lattice translation, the $\bm{q}=0$ magnetic order considered here does not enlarge the unit cell and breaks the time-reversal symmetry at the macroscopic level.
Nevertheless, the electronic bands remain doubly degenerate at each momentum due to the $\mathcal{PT}$ symmetry\cite{watanabe2024Magnetica}.
An example is the magnetic monopole order, represented by layer-staggered out-of-plane spin polarization in the bilayer model.

Superconductivity in such magnetic states has been studied theoretically~\cite{Sumita2016Multipole,sumita2017,watanabe2022,szabo2024Superconductivityinduced,amin2024Kramers,jakubczyk2026Composite}.
Reference~\onlinecite{Sumita2016Multipole} showed within the mean-field theory that in a locally noncentrosymmetric zigzag-chain model with prescribed magnetic molecular fields the conventional BCS state is robust against the magnetic monopole order, while magnetic toroidal order induces finite-momentum pairing states.
Odd-parity magnetic multipole fluctuations have also been investigated as a possible pairing mechanism~\cite{ishizuka2018Oddparity,nogaki2024Fieldinduced,Nogaki2026Monopole}, and it has been shown that such fluctuations can stabilize odd-parity superconductivity in a two-sublattice Hubbard model with strong antisymmetric spin-orbit coupling (ASOC)~\cite{ishizuka2018Oddparity}.

The stability of superconductivity against the magnetic monopole order can be attributed to the symmetry of the band structure. The $\mathcal{PT}$ symmetry prohibits the spin splitting of the band dispersion, and the magnetic monopole order allows only higher-order asymmetry in the band dispersion~\cite{watanabe2018}, unlike the magnetic quadrupole and toroidal order. The absence of spin splitting and pronounced asymmetry, which are expected to suppress superconductivity, implies robustness of superconductivity within the mean-field theory. 
However, this argument does not necessarily apply to systems with symmetry-protected Dirac band crossings. Because the symmetry-protected band degeneracy can be lifted by the magnetic monopole order, the band dispersion and Bloch wave functions may be significantly modified in this case. The reconstruction of Bloch wave functions has a nontrivial effect on magnetism and superconductivity, as clarified by recent studies~\cite{kitamura2026Quantum}. Therefore, unusual behavior in fluctuation-mediated superconductivity is expected, and it is desirable to elucidate it.

Our work is partly motivated by recent studies of the locally noncentrosymmetric heavy-fermion superconductor
CeRh$_2$As$_2$~\cite{khim2021Fieldinduced}, which is a candidate material for the coexistence of odd-parity monopole magnetism and superconductivity.
Although a quadrupole density wave has been proposed for the ordered phase below $T_0\sim 0.5$ K (phase I)~\cite{hafner2022Possible}, subsequent experimental and theoretical studies have highlighted the importance of magnetism~\cite{kibune2022Observation,chajewski2024Discoverya,khim2025Coexistence,chen2024QuasiTwoDimensional,numa2026Multipolar,hackner2026Multiorbital}. 
Nuclear quadrupole resonance (NQR) and nuclear magnetic resonance (NMR) studies suggest the coexistence of superconductivity and odd-parity antiferromagnetic order~\cite{kibune2022Observation} with a magnetic monopole component~\cite{ogata2024Appearance} and an additional in-plane incommensurate modulation~\cite{ogata2026Incommensurate}.

The electronic structure of CeRh$_2$As$_2$ has been studied using band structure calculations and angle-resolved photoemission spectroscopy (ARPES) experiments~\cite{chen2024Coexistence,ishizuka2024Correlationinduced,Chen_ARPES_CeRh2As2,Wu_ARPES_CeRh2As22024}.
The DFT+$U$ calculations~\cite{ishizuka2024Correlationinduced} have predicted the Dirac point at the $M$ point, which is protected by nonsymmorphic crystalline symmetry, near the Fermi level, and its signature has been observed in the ARPES experiment~\cite{chen2024Coexistence}.
Constructing a periodic Dirac-Anderson model for CeRh$_2$As$_2$, Ref.~\onlinecite{Nogaki2026Monopole} showed that quantum geometry associated with the Dirac band favors uniform magnetic monopole fluctuations and leads to competing even- and odd-parity superconducting instabilities. 
However, the effects of magnetic monopole order on superconductivity were not investigated there.

Motivated by these theoretical and experimental developments, we aim to elucidate the interplay between superconductivity and magnetic monopole order from a general rather than a material-specific perspective. 
In this work, we investigate a bilayer Rashba--Hubbard model with a nonsymmorphic Dirac band crossing at the $M$ point.
We phenomenologically introduce a molecular field arising from the magnetic monopole order and calculate the multipole susceptibilities and the effective pairing interaction within the random-phase approximation (RPA). Superconducting instability is examined by solving the linearized Eliashberg equation.
The magnetic monopole order opens a gap at the Dirac crossing and suppresses uniform magnetic monopole fluctuations. The symmetry reduction allows even- and odd-parity superconducting gap functions to mix. 
Our model enables us to study even-parity-dominant and odd-parity-dominant superconducting states by varying the ASOC strength. We find that significant parity mixing occurs in the odd-parity-dominant superconducting state. Although the pairing interaction mediated by magnetic fluctuations is suppressed as a result of the gap opening, superconductivity is robust against the magnetic monopole order, and is even enhanced for even-parity-dominant superconducting states.
Our analysis suggests a mechanism for the enhancement of superconductivity: the modification of Bloch wave functions due to the ASOC and magnetic monopole field favors intraband pairing near the $M$ point.

We also calculate spin susceptibility in the superconducting state using phenomenological mixed-parity gap functions. 
This calculation is expected to be useful for understanding multiple superconducting phases in CeRh$_2$As$_2$, which exhibits two superconducting phases under a magnetic field applied along the $c$ axis~\cite{khim2021Fieldinduced,landaeta2022FieldAngle,semeniuk2023Decoupling,khanenko2025Phase}.
The two superconducting phases have been expected to arise from a possible superconducting parity transition enabled by local inversion-symmetry breaking~\cite{yoshida2012Pairdensitya,LNCSC_review}.
However, NMR measurements observed a reduction in Knight shift in both low- and high-field superconducting phases~\cite{ogata2023Parity,ogata2026HighField}, although a theory of the superconducting parity transition predicted no reduction in Knight shift in the odd-parity superconducting state in the high-field region~\cite{yoshida2012Pairdensitya,maruyama2012Locally}.
Recent experiments detected magnetic order in the high-field superconducting phase~\cite{ogata2023Parity,ogata2024Appearance}, and therefore the discrepancy could be resolved by considering the coexisting magnetic monopole order.
Our calculations reveal a decrease of spin susceptibility below the superconducting transition temperature and imply that parity mixing in the superconducting order parameter may account for the reduction in the Knight shift in CeRh$_2$As$_2$.

Sections~\ref{sec:model} and \ref{sec:method} introduce
the model and theoretical framework, respectively.
Sections~\ref{sec:fluctuations} and
\ref{sec:superconductivity} present the results of microscopic calculations for
multipole fluctuations and superconductivity, and in Sec.~\ref{sec:sc_response} we show spin susceptibility in the superconducting state.
In Sec.~\ref{sec:summary}, we summarize the results and discuss related issues.

\section{Model}
\label{sec:model}
\begin{figure}[t]
\centering
\includegraphics[width=\columnwidth]{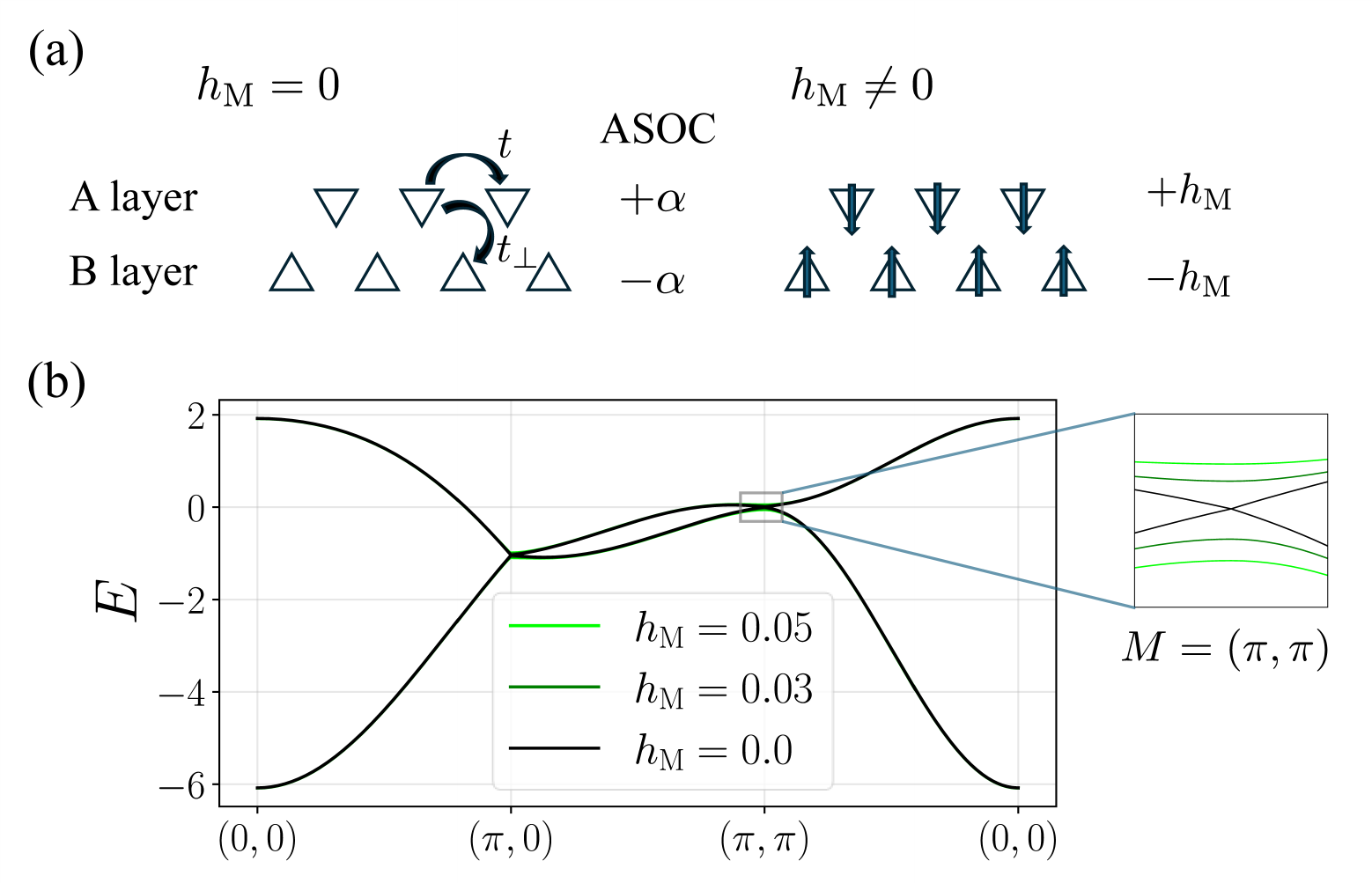}
\caption{(a) Schematic illustration of the bilayer Rashba--Hubbard model with magnetic monopole order.
(b) One-body band dispersion for $h_{\mathrm M}=0$, $0.03$, and $0.05$, with an enlargement of the $M$-point Dirac band in the inset.
The ASOC parameter is set to $\alpha=0.225$.}
\label{fig:schematic_pic_band}
\end{figure}

We analyze a two-dimensional bilayer Rashba--Hubbard model to investigate the effects of magnetic monopole order on multipole fluctuations and superconductivity.
Figure~\ref{fig:schematic_pic_band}(a) illustrates the model.
We consider a stacking structure with nonsymmorphic crystalline symmetry, where the upper and lower layers are shifted relative to each other by a half-lattice translation.
The noninteracting Hamiltonian is as follows.
\begin{equation}
\begin{aligned}
H_0&=\sum_\k\bm c^\dagger_\k\hat H_0(\k)\bm c_\k,\\
\hat H_0(\k)&=\varepsilon_1(\k)\sigma^0\otimes\tau^0
+\varepsilon_2(\k)\sigma^0\otimes\tau^+\\
&\quad+\varepsilon_2(-\k)\sigma^0\otimes\tau^-
+\alpha\bm g(\k)\cdot\bm\sigma\otimes\tau^z.
\end{aligned}
\label{eq:h0}
\end{equation}
Here, $\bm c_\k$ is a four-component vector of annihilation operators with components $\bm c_{\k}=(c_{\k\mathrm{A}\uparrow},c_{\k\mathrm{B}\uparrow},c_{\k\mathrm{A}\downarrow},c_{\k\mathrm{B}\downarrow})$, where $s=\uparrow,\downarrow$ and $m=\mathrm{A},\mathrm{B}$ denote spin and layer degrees of freedom, respectively. 
To represent the Hamiltonian matrix, we use $\sigma$ and $\tau$ for Pauli matrices acting in spin and sublattice spaces, respectively, and $\tau^\pm=(\tau^x\pm i\tau^y)/2$. 
The intralayer and interlayer hopping terms including the chemical potential are given by 
\begin{align*}
\varepsilon_1(\k)&=-2t(\cos k_x+\cos k_y)-\mu,\\
\varepsilon_2(\k)&=-t_\perp(1+e^{-ik_x})(1+e^{-ik_y}),
\end{align*}
respectively. 
The point group of the model is $D_{4h}$, while the space group contains glide symmetry and thus is nonsymmorphic.
The interlayer hopping vanishes on the Brillouin-zone boundary, reflecting the nonsymmorphic crystal structure. 
The last term in the single-particle Hamiltonian \mbox{$\alpha\bm g(\k)\cdot\bm\sigma\otimes\tau^z$} represents a layer-dependent ASOC arising from local inversion-symmetry breaking\cite{LNCSC_review}, and we assume a simple form
$\bm g(\k)=(\sin k_y,-\sin k_x,0)$.
Both the interlayer hopping $\varepsilon_2(\k)$ and the ASOC $\bm{g}(\k)$ vanish at time-reversal-invariant momenta (TRIM) on the Brillouin-zone boundary, such as the $M$ [$\k_{\rm M}=(\pi,\pi)$] and $X$ [$\k_{\rm X}=(\pi,0)$] points. Therefore, the electronic states are fourfold degenerate at these momenta and form Dirac electrons for finite ASOC\cite{young2015Dirac}. We will focus on the Dirac electron band around the $M$ point in this study.
We fix the hopping parameters as $t=0.26$ and $t_{\perp}=1.0$ unless otherwise specified.

The molecular field corresponding to the magnetic structure in Fig.~\ref{fig:schematic_pic_band}(a) is phenomenologically introduced through the magnetic monopole field $h_{\rm M}$ as
\begin{equation}
\begin{aligned}
\hat{H}_{\mathrm{monopole}}=h_{\mathrm M}
\sigma^z\otimes\tau^z.
\label{eq:hm}
\end{aligned}
\end{equation}
This field couples to the layer-staggered spin polarization along the $z$ direction. 
It breaks the spatial inversion symmetry $\mathcal P$ and the time-reversal symmetry $\mathcal T$, 
while preserving the combined $\mathcal{PT}$ symmetry. 
Since $(\mathcal{PT})^2=-1$ for spinful electrons, each band remains doubly degenerate in contrast to noncentrosymmetric systems that preserve time-reversal symmetry. 
The unitary point-group symmetry is reduced from $D_{4h}$ to $D_4$. 
Throughout this work, the molecular field $h_{\mathrm M}$ is treated as a phenomenological parameter rather than being determined 
self-consistently from the magnetic order parameter.
Expanding the one-body Hamiltonian to first
order in momentum $\bm{p}$ around the $M$ point and
omitting the constant energy shift, we obtain
the effective Dirac Hamiltonian
\begin{equation}
\begin{aligned}
&\hat{H}_\mathrm{Dirac}({\bm{p}})=\alpha(-p_y\sigma^x+p_x\sigma^y)\otimes\tau^z+h_\mathrm{M}\sigma^z\otimes\tau^z,
\label{eq:Dirac_Ham}
\end{aligned}
\end{equation}
where $\bm{k}=(\pi,\pi)+\bm{p}$. 
This Hamiltonian is regarded as a set of massive Dirac fermion models, where the mass is introduced by the magnetic monopole order\cite{smejkal2017Electric}. Therefore, the gapless Dirac electron states in the absence of the magnetic monopole order become gapped when the molecular field $h_{\mathrm M}$ is finite.

Diagonalization of the one-body Hamiltonian $H=H_0+H_\mathrm{monopole}$ yields the band dispersions in the whole Brillouin zone,
\begin{equation}
E_\pm(\k)=\varepsilon_1(\k)\pm
\sqrt{|\varepsilon_2(\k)|^2+\alpha^2|\bm g(\k)|^2+h_{\mathrm M}^2}.
\label{eq:bands}
\end{equation}
As mentioned above, each branch is twofold degenerate. 
At zero molecular field $h_{\rm M}=0$, the two doubly degenerate branches meet at the fourfold $M$-point Dirac crossing because $\varepsilon_2(\k_{\rm M}) = \bm g(\k_{\rm M}) =0$. 
At $h_{\mathrm M}=0$, we set the chemical potential $\mu=4t$ so that the Fermi level coincides with the Dirac point at the $M$ point. 
A finite magnetic monopole field $h_{\mathrm M}$ separates the two doublets by $2|h_{\mathrm M}|$ at the $M$ point. For finite $h_{\mathrm M}$, the chemical potential is adjusted to keep the particle filling fixed.
Figure~\ref{fig:schematic_pic_band}(b) compares the one-body band dispersions at $h_{\mathrm M}=0$, $0.03$, and $0.05$. 

Taking into account the onsite Hubbard interaction
\begin{equation}
H_{\mathrm{int}}=U\sum_{i,m}n_{im\uparrow}n_{im\downarrow},
\label{eq:hint}
\end{equation}
where $i$ labels the unit cell and $n_{ims}=c^\dagger_{ims}c_{ims}$, we study
the bilayer Rashba--Hubbard model given by $H=H_0+H_\mathrm{monopole}+H_\mathrm{int}$ in the following.

\section{Method}
\label{sec:method}
We investigate magnetic fluctuations and superconductivity using the random-phase approximation (RPA) and the linearized Eliashberg equation. 
These methods are standard theoretical approaches widely employed to study superconductivity in strongly correlated electron systems\cite{scalapino1986wave,yanase2003Theory}. 

We write $k=(\k,i\omega_n)$ and $q=(\q,i\Omega_l)$, where $\omega_n=(2n+1)\pi T$ and $\Omega_l=2l\pi T$ are fermionic and bosonic Matsubara frequencies, respectively. 
The noninteracting Green function is defined as
\begin{equation}
\hat G(k)=\left[i\omega_n\hat 1_4-\hat H_0(\k)
-\hat H_\mathrm{monopole}\right]^{-1},
\label{eq:green}
\end{equation}
where $\hat 1$ represents the identity matrix.
The irreducible susceptibility is given by
\begin{equation}
\chi^{(0)}_{\alpha\beta\gamma\delta}(q)
=-\frac{T}{N}\sum_k G_{\alpha\gamma}(k)G_{\delta\beta}(k+q),
\label{eq:chi0}
\end{equation}
where $N$ is the number of momentum points in the Brillouin zone. 
We define the generalized susceptibility as
\begin{equation}
\hat\chi(q)=\left[\hat 1_{16}-\hat\chi^{(0)}(q)\hat\Gamma^0\right]^{-1}
\hat\chi^{(0)}(q),
\label{eq:rpa}
\end{equation}
where the index pairs $(\alpha\beta)$ and $(\gamma\delta)$ in Eq.~\eqref{eq:chi0} correspond to the row and column indices of the matrix, respectively.
The onsite vertex is nonzero only when all four layer indices coincide. 
Its nonzero elements for spin indices are
\begin{equation}
\Gamma^0_{\uparrow\downarrow\uparrow\downarrow}
=\Gamma^0_{\downarrow\uparrow\downarrow\uparrow}
=-\Gamma^0_{\uparrow\uparrow\downarrow\downarrow}
=-\Gamma^0_{\downarrow\downarrow\uparrow\uparrow}=U.
\label{eq:vertex}
\end{equation}
For later use, we define the Stoner factor by
\begin{equation}
 \alpha_{\mathrm S}=\max_{\q}\lambda_{\max}
 \left[\hat\Gamma^0\hat\chi^{(0)}(\q,0)\right],
\label{eq:stoner}
\end{equation}
where $\lambda_{\max}[X]$ is the largest eigenvalue of the matrix $X$.

To study superconducting instability, we solve the linearized Eliashberg equation,
\begin{equation}
\begin{split}
\lambda^{\Gamma}\Delta^{\Gamma}_{\alpha\beta}(k)=\frac{T}{N}\sum_{k'}
V_{\alpha\mu\nu\beta}(k-k')G_{\mu\xi}(k')\Delta^{\Gamma}_{\xi\eta}(k')G_{\nu\eta}(-k'),
\end{split}
\label{eq:eliashberg}
\end{equation}
by calculating the effective pairing interaction,
\begin{equation}
\hat V(q)=\frac12\hat\Gamma^0+
\hat\Gamma^0\hat\chi(q)\hat\Gamma^0.
\label{eq:pair_vertex}
\end{equation}
Fermionic antisymmetry requires
$\hat\Delta(k)=-\hat\Delta^T(-k)$.
Here, $\lambda^\Gamma$ denotes the eigenvalue 
of the linearized Eliashberg equation in the 
irreducible representation $\Gamma$.
The superconducting transition occurs when
the leading eigenvalue reaches unity,
$\lambda^\Gamma(T_{\rm c})=1$, and therefore, the maximum eigenvalue indicates the corresponding superconducting instability when the calculations are performed at a fixed temperature.
In the following calculations of the RPA and the Eliashberg equation, we adopt a temperature $T=0.001$ and a $256\times256$ mesh in momentum space. 
To efficiently handle the Matsubara frequency dependence, 
we employ the intermediate representation (IR) basis \cite{shinaoka2017Compressing} and the associated sparse-sampling technique \cite{li2020Sparse}, implemented using the sparse-ir library \cite{wallerberger2023sparseir}.
The IR basis is constructed with a truncation 
tolerance of $10^{-15}$ and a frequency cutoff 
$\omega_{\max}$ set to 1.1 times the bandwidth.

For each ASOC strength $\alpha$, 
we choose the onsite interaction $U$ such that the 
Stoner factor defined in Eq.~\eqref{eq:stoner} 
is $\alpha_{\mathrm S}=0.9$ at $h_{\mathrm M}=0$.
To study the effects of magnetic monopole order, we vary the magnetic monopole field $h_{\mathrm M}$ with fixed $U$ and the particle filling $n$. The resulting values of $(n,U)$ are  $(1.20287,1.61562)$ and $(1.19145,1.71517)$ for $\alpha=0.175$ and $0.225$, respectively, where $n=2$ corresponds to full filling.

\section{Multipole fluctuations}
\label{sec:fluctuations}
First, we discuss the multipole fluctuations.
We define the susceptibilities for multipole operators $O^\xi$ and $O^\eta$ as
\begin{equation}
\chi^{\xi\eta}(\q)=\sum_{\alpha\beta\gamma\delta}
(O^\xi)_{\alpha\beta}\chi_{\beta\alpha\gamma\delta}(\q,0)
(O^\eta)_{\gamma\delta}.
\label{eq:multipole}
\end{equation}
We focus on four types of magnetic multipole
fluctuations that can be enhanced by the onsite
repulsive interaction: out-of-plane magnetic
dipole $(O^\xi,O^\eta)=(\sigma^z\otimes\tau^0,\sigma^z\otimes\tau^0)$, in-plane
magnetic dipole $(\sigma^+\otimes\tau^0,\sigma^-\otimes\tau^0)$,
magnetic quadrupole $(\sigma^+\otimes\tau^z,\sigma^-\otimes\tau^z)$,
and magnetic monopole $(\sigma^z\otimes\tau^z,\sigma^z\otimes\tau^z)$
fluctuations, where
$\sigma^\pm=(\sigma^x\pm i\sigma^y)/\sqrt{2}$.

\begin{figure}[!tbp]
\centering
\includegraphics[width=0.9\columnwidth]{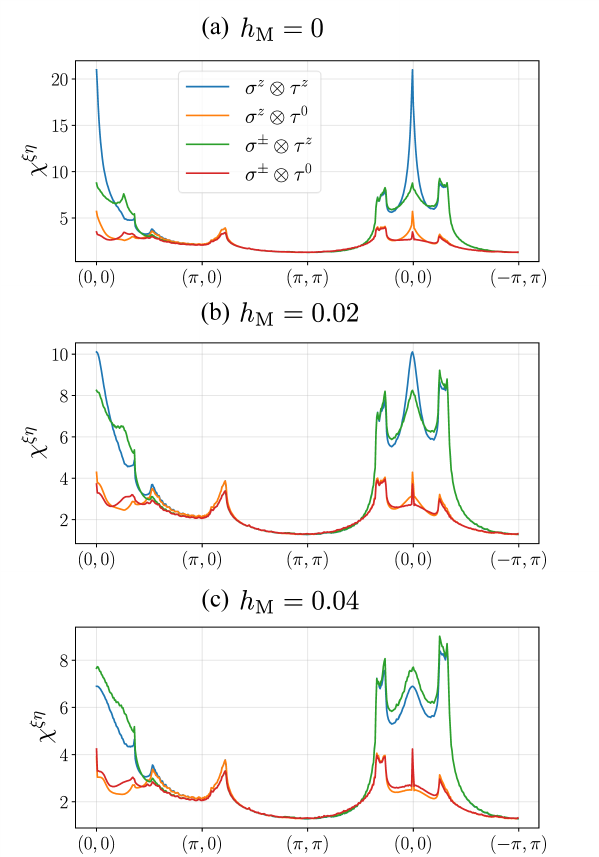}
\caption{Static multipole susceptibilities
at $\alpha=0.225$ and $T=0.001$ for
(a) $h_{\mathrm M}=0$,
(b) $h_{\mathrm M}=0.02$, and
(c) $h_{\mathrm M}=0.04$.}
\label{fig:multipoles}
\end{figure}

The multipole susceptibilities at $\alpha=0.225, h_\mathrm{M}=0$ are shown in Fig.~\ref{fig:multipoles}(a). 
The dominant magnetic fluctuation is obtained in the magnetic monopole channel for $\sigma^z\otimes\tau^z$ at $\q=0$. 
The magnetic structure corresponding to this fluctuation is illustrated in Fig.~\ref{fig:schematic_pic_band}(a):  the two layers acquire opposite spin polarizations. The zero wave vector does not imply a uniform magnetization, and the magnetization is compensated in the unit cell. 
The dominance of this fluctuation indicates proximity to a magnetic-monopole instability, motivating our introduction of the corresponding molecular field.
Odd-parity magnetic quadrupole fluctuations provide the subleading component, and the even-parity magnetic susceptibilities are smaller than their odd-parity counterparts.

Recent theoretical studies have demonstrated that quantum geometry can influence magnetic fluctuations\cite{Kitamura2024Geometry,kitamura2026Quantuma,Kudo2026OddParity,oh2026Magnetica,shimizu2026Magnetic,oh2026Quantum,kitamura2026Quantum,kitamura2026QuantumGeometryDriven}, and its effect is significant in the presence of band degeneracy~\cite{Kitamura2024Geometry,kitamura2026Quantuma}. Therefore, the magnetic monopole fluctuations found in our study are likely related to quantum geometric effects\cite{Kudo2026OddParity,Nogaki2026Monopole}. 
In Appendix~\ref{sec:geometry}, we demonstrate that quantum geometry favors magnetic monopole fluctuations. Because the quantum geometry of Dirac electron bands is sensitive to opening the gap, magnetic fluctuations are expected to be modified by the magnetic monopole field $h_{\rm M}$.

Figures~\ref{fig:multipoles}(b) and \ref{fig:multipoles}(c) show the multipole fluctuations 
at $h_{\mathrm M}=0.02$ and $0.04$, respectively. 
As expected, the peak of susceptibility indicating uniform magnetic monopole fluctuation is substantially suppressed by increasing the molecular field.  
By contrast, magnetic quadrupole fluctuations are robust because they are transverse to magnetic monopole fields. 
At $h_{\mathrm M}=0.04$, magnetic quadrupole fluctuations at a finite wave vector become dominant.

The significant suppression of magnetic monopole fluctuations can be understood as follows. 
The $\bm{q}=\bm{0}$ component of the magnetic monopole fluctuations arises largely from interband excitations.
The magnetic monopole field generates a mass for Dirac electrons near the $M$ point and increases the interband excitation energy while reducing the interband matrix elements of the magnetic monopole operator. 
As a result, the uniform magnetic monopole susceptibility is decreased.

\section{Superconductivity}
\label{sec:superconductivity}

Next, let us turn to superconductivity.
To discuss the symmetry and order parameter in the superconducting states, we decompose the superconducting gap function as
\begin{equation}
\hat\Delta(k)=\sum_{\mu}
\left\{\left[\psi^\mu(k)\sigma^0+\bm d^\mu(k)\cdot\bm\sigma\right]
i\sigma^y\right\}\otimes\tau^\mu,
\label{eq:gap_decomposition}
\end{equation}
where $\psi^\mu$ denotes the spin-singlet component and $d_\nu^\mu$ the spin-triplet component; $\mu$ labels the layer matrix and $\nu$ 	the component of the $d$-vector. 
For simplicity, the superscript $\Gamma$ for the irreducible representations in the gap functions is omitted hereafter.

The momentum and frequency dependence of each component is constrained by fermionic antisymmetry and point-group symmetry.
At $h_{\mathrm M}=0$, the point group of the system is $D_{4h}$, and the irreducible representations are even-parity representations, $A_{1g}$, $A_{2g}$, $B_{1g}$, $B_{2g}$, $E_g$, and odd-parity ones $A_{1u}$, $A_{2u}$, $B_{1u}$, $B_{2u}$, $E_u$. 
A finite magnetic monopole field $h_{\mathrm M}$ reduces the point-group symmetry from $D_{4h}$ to $D_{4}$, and the irreducible representations become $A_{1}$, $A_{2}$, $B_{1}$, $B_{2}$, $E$. 
We note that the magnetic monopole order belongs to the $A_{1u}$ representation, and the magnetic point group can be written as $\mathcal{M}=D_4\cup(\mathcal{PT})D_4$. 
Table~\ref{tab:compatibility} shows the correspondence between the irreducible representations of $D_{4h}$ and $D_{4}$.
Upon symmetry reduction, even- and odd-parity components under $D_{4h}$ symmetry become coupled in a manner that breaks time-reversal symmetry. 
The resulting symmetry of superconductivity corresponds to that referred to as monopole superconductivity\cite{chazono2023Piezoelectric}.

\begin{table}[ht]
\caption{Correspondence of irreducible representations between the parent state and the magnetic monopole state. The superconducting order parameters are classified by the $D_{4}$ point group in the magnetic monopole state, and they are described by time-reversal-symmetry-breaking linear combinations of order parameters in the parent state with the $D_{4h}$ point group symmetry.} 
\label{tab:compatibility}
\begin{ruledtabular}
\begin{tabular}{cc}
Parent state ($D_{4h}$) & Magnetic monopole state ($D_{4}$)\\
\hline
$A_{1g}+iA_{1u}$ & $A_1$\\
$A_{2g}+iA_{2u}$ & $A_2$\\
$B_{1g}+iB_{1u}$ & $B_1$\\
$B_{2g}+iB_{2u}$ & $B_2$\\
$E_g+iE_u$ & $E$
\end{tabular}
\end{ruledtabular}
\end{table} 

\subsection{Superconducting states at zero magnetic monopole field}

\begin{figure}[bp]
\centering
\includegraphics[width=0.85\columnwidth]{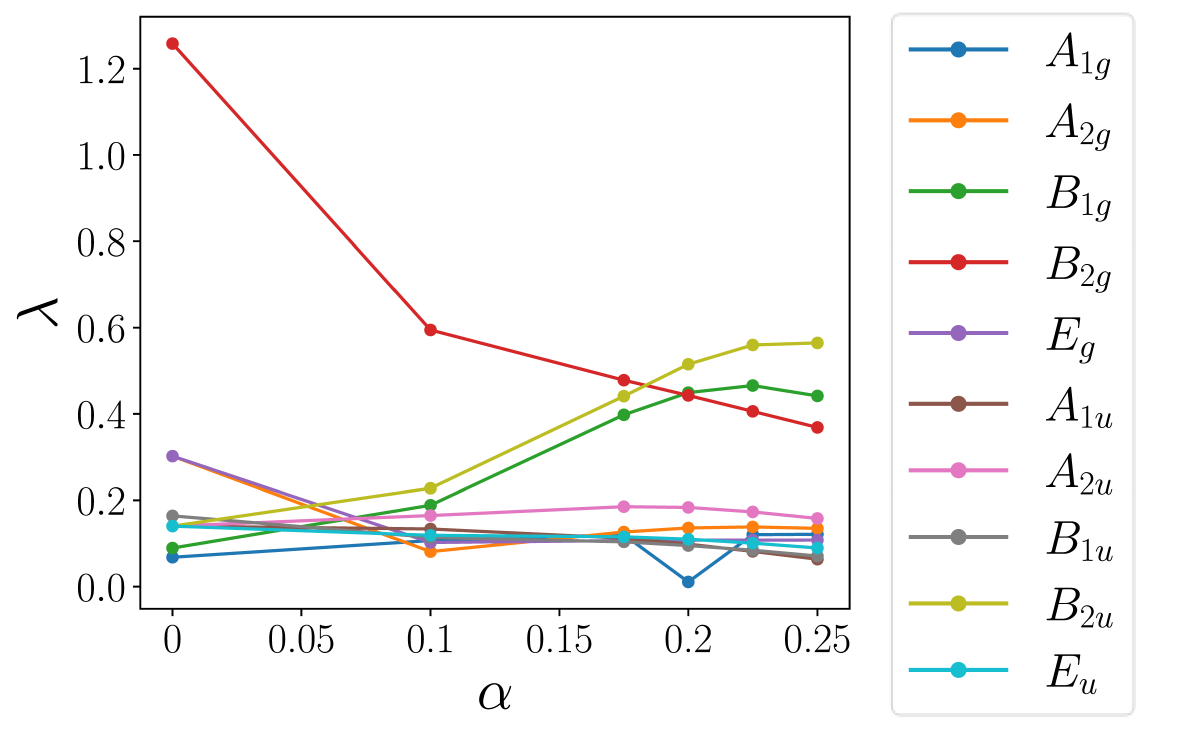}
\caption{ASOC $\alpha$ dependence of superconducting eigenvalues $\lambda^\Gamma$ in the parent state at $h_{\mathrm M}=0$. We choose the onsite Coulomb interaction $U$ for each ASOC so that the Stoner factor is $\alpha_{\mathrm S}=0.9$.}
\label{fig:lambda_alpha}
\end{figure}

First, we discuss the superconducting states in the parent state without a magnetic monopole order.
Figure~\ref{fig:lambda_alpha} shows the ASOC dependence of the superconducting eigenvalues at $h_{\rm M}=0$. 

In our model, the parity of the leading superconducting instability depends on the strength of the ASOC.
The eigenvalue of the Eliashberg equation for the $B_{2g}$ representation is the largest in the weak ASOC region, indicating the even-parity superconductivity. The eigenvalue decreases with increasing ASOC $\alpha$. By contrast, the eigenvalue for the $B_{2u}$ representation increases and becomes largest in the large ASOC region. This is consistent with previous studies for similar models, which have reported that magnetic anisotropy induced by spin-orbit coupling favors spin-triplet superconductivity\cite{ishizuka2018Oddparity,LNCSC_review}. 

As shown above, even-parity and odd-parity superconducting states are stabilized in our model depending on the ASOC strength. This allows us to discuss effects of the magnetic monopole field on superconductivity in both the even-parity-dominant and odd-parity-dominant regimes. 
We choose $\alpha=0.175$ and $\alpha=0.225$ as representative parameters for the even- and odd-parity-dominant superconducting states, respectively.
Note that the even-parity $B_{2g}$ and odd-parity $B_{2u}$ representations reduce to the same irreducible representation in the presence of a finite magnetic monopole field. Therefore, the superconducting order parameters of these representations can mix.

\subsection{Odd-parity-dominant superconductivity in the magnetic monopole state}
\label{sec:odd_field}

\begin{figure}[htbp]
\centering
\includegraphics[width=0.75\columnwidth]{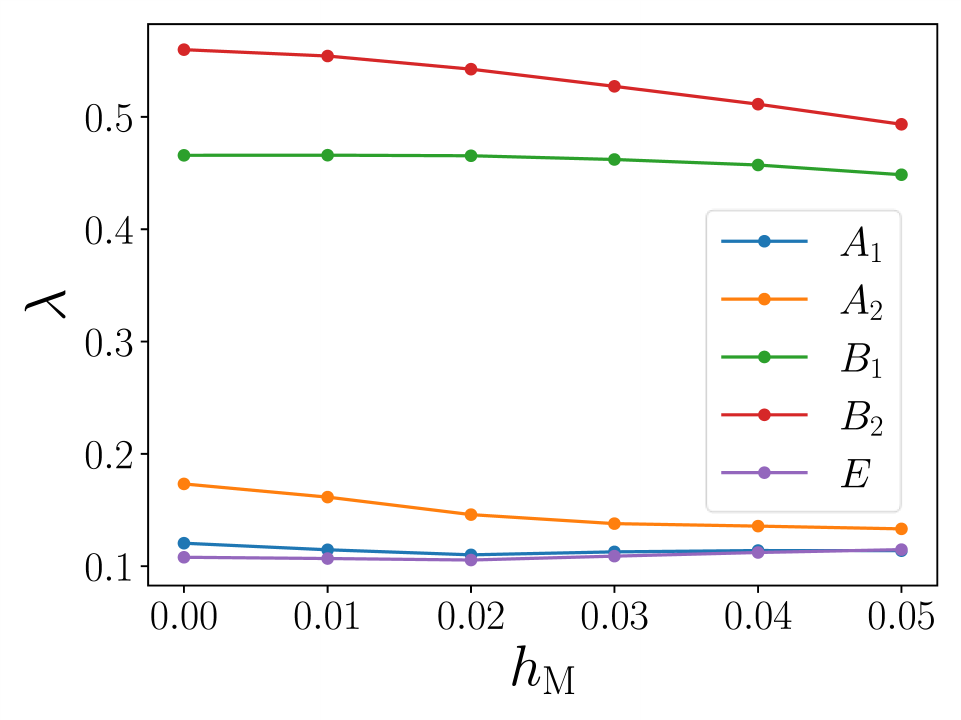}
\caption{Superconducting eigenvalues for
each irreducible representation in the magnetic monopole state as a function of the magnetic monopole field $h_{\rm M}$. We set the ASOC
$\alpha=0.225$.}
\label{fig:labmda_alpha=0.225}
\end{figure} 

Here, we study the odd-parity-dominant superconducting state.
The leading superconducting state is the $B_{2u}$ state for $\alpha=0.225$ in the absence of the magnetic monopole field. 
Upon introduction of a finite magnetic monopole field, the $B_{2u}$ state evolves into the parity-mixed $B_{2}$ state.
The field-dependent eigenvalues of the Eliashberg equation are shown in Fig.~\ref{fig:labmda_alpha=0.225}. 
Although the $B_{2}$ state remains the leading superconducting instability, its eigenvalue decreases monotonically over the entire range of $h_\mathrm{M}$. 
This behavior is naturally expected because the suppression of magnetic monopole fluctuations by the molecular field is unfavorable for superconducting pairing.

\begin{figure}[!tbp]
\centering
\includegraphics[width=0.9\columnwidth]{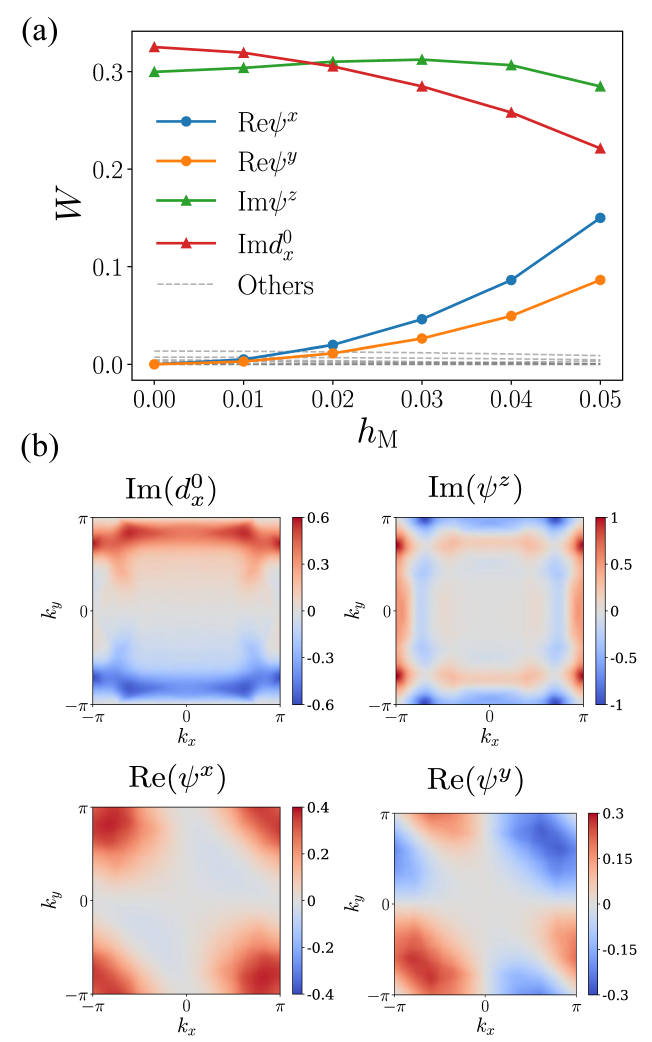}
\caption{(a) Weights of the superconducting gap
components in the $B_2$ representation at
$\alpha=0.225$.
The weight of each component defined in
Eq.~\eqref{eq:gap_weight} is plotted as a function
of the magnetic monopole field $h_{\mathrm M}$.
Due to rotational symmetry, the
$d_x^0$ and $d_y^0$ components have equal weights,
and thus only the former is shown.
(b) Momentum dependence of each component of
the gap function for $h_{\mathrm M}=0.05$.
The average over the two lowest fermionic
Matsubara frequencies, $\omega_n=\pm\pi T$,
is shown.}
\label{fig:gap_vs_h_odd_Gap_momentum}
\end{figure}

Figure~\ref{fig:gap_vs_h_odd_Gap_momentum}(a) shows the weight of order parameter components $W$, which are defined as
\begin{equation}
\begin{aligned}
&W_{\mathrm{Re}/\mathrm{Im}\ \psi^\mu}=\frac{\sum_{k}|\mathrm{Re}/\mathrm{Im}\ \psi^{\mu}(k)|^2}{\sum_{k,\mu'}(|\psi^{\mu'}(k)|^2+|\bm{d}^{\mu'}(k)|^2)},\\
&W_{\mathrm{Re}/\mathrm{Im}\ d_{\nu}^{\mu}}=\frac{\sum_{k}|\mathrm{Re}/\mathrm{Im}\ d_{\nu}^{\mu}(k)|^2}{\sum_{k,\mu'}(|\psi^{\mu'}(k)|^2+|\bm{d}^{\mu'}(k)|^2)}.
\end{aligned}
\label{eq:gap_weight}
\end{equation}
The overall phase of the gap function is chosen
such that the dominant odd-parity components
are purely imaginary.
At zero magnetic monopole field $h_{\rm M}=0$, the superconducting order parameter contains large weights of the $\operatorname{Im}d_x^0$ and $\operatorname{Im}d_y^0$ components; the latter is omitted from the plot because the two components are related by rotational symmetry and thus have the same weight. 
A comparable weight of the $\operatorname{Im}\psi^z$ component, which corresponds to the sublattice-odd pair-density-wave state in the bilayer-Rashba model~\cite{yoshida2012Pairdensitya}, is also present, although it is suppressed with increasing ASOC. 

As the magnetic monopole field increases, the weights of the odd-parity $d_x^0$ and $d_y^0$ components decrease, and the even-parity spin-singlet components $\operatorname{Re}\psi^x$ and $\operatorname{Re}\psi^y$ of inter-sublattice pairing acquire appreciable weights. The odd-parity $\operatorname{Im}\psi^z$ component is less sensitive to the magnetic monopole order and becomes larger than the $d_x^0$ component in the large $h_{\rm M}$ region. Figure~\ref{fig:gap_vs_h_odd_Gap_momentum}(b) shows the momentum dependence of these four components at $h_{\mathrm M}=0.05$. 
These results support field-induced reconstruction of the internal structure of the superconducting order parameter.

The origin of parity mixing in the superconducting order parameter can be understood from two perspectives: symmetry breaking and changes in magnetic fluctuations.
First, the magnetic monopole field breaks inversion symmetry, thereby allowing superconducting gap components with different parities to mix. Furthermore, the closer the superconducting eigenvalues of the even- and odd-parity representations are in the absence of the magnetic monopole field, the larger the induced even-parity component is expected to be.
Second, changes in magnetic multipole fluctuations may favor the induced inter-sublattice spin-singlet component. 
Conventional spin fluctuations generally provide a repulsive interaction in the spin-singlet channel when the sign change of the superconducting gap function is not taken into account.
However, the dominant odd-parity magnetic multipole fluctuations considered here reverse the sign of the interaction in the inter-sublattice pairing channel, resulting in an attractive interaction for the inter-sublattice spin-singlet component~\cite{nogaki2024Fieldinduced}.
In contrast, the in-plane magnetic
quadrupole fluctuations give competing
contributions to the in-plane spin-triplet
components.
Consequently, the reduction in magnetic anisotropy may favor the inter-sublattice spin-singlet component over the in-plane spin-triplet components.
These considerations suggest that the symmetry reduction caused by the magnetic monopole field allows parity mixing in superconducting order parameters, and the proximity of competing superconducting eigenvalues and changes in magnetic multipole fluctuations cooperatively enhance the induced even-parity component.

\subsection{Even-parity-dominant superconductivity in the magnetic monopole state}
\label{sec:even_field}
\begin{figure}[!tbp]
\centering
\includegraphics[width=1.0\columnwidth]{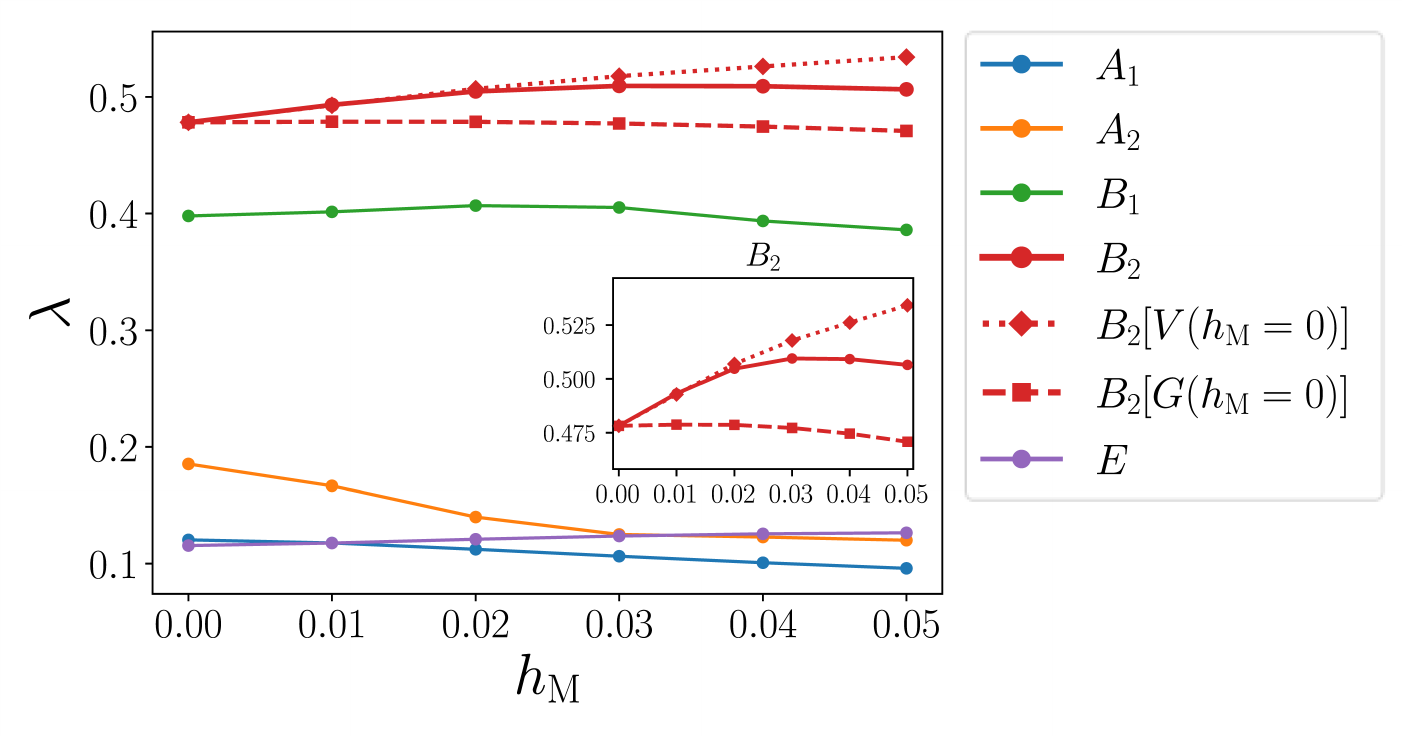}
\caption{Magnetic-monopole-field dependence of superconducting eigenvalues for each irreducible representation at $\alpha=0.175$. 
The inset shows the eigenvalues in the $B_2$ representation on an expanded vertical scale.
The dotted and dashed lines represent the results for the $B_2$ representation obtained by fixing the effective pairing interaction $V$ and the Green functions $G$ at their zero-field values, respectively.}
\label{fig:even_eigenvalues}
\end{figure}

Next, we discuss the even-parity-dominant superconducting state.
For the ASOC $\alpha=0.175$, the leading superconducting
instability is the
even-parity $B_{2g}$ state in the absence of the
magnetic monopole field, and it evolves into the parity-mixed $B_2$ state.
Figure~\ref{fig:even_eigenvalues} shows the magnetic-monopole-field dependence of the superconducting
eigenvalues.
The eigenvalue in the $B_2$ representation increases with increasing $h_{\mathrm M}$ in the weak field regime, in contrast to its decreasing behavior in the odd-parity-dominant state for $\alpha=0.225$.
This indicates an enhancement of superconductivity by the magnetic monopole order, which is unexpected 
because magnetic order usually suppresses superconductivity.
In this regime, the components of the gap function remain almost unchanged, while the symmetry reduction enables the odd-parity components to mix. 

To clarify the origin of the enhancement of superconductivity, we first performed calculations in which the effective pairing interaction was fixed at that for $h_\mathrm{M}=0$. 
As shown by the dotted line in Fig.~\ref{fig:even_eigenvalues}, the enhancement of the superconducting eigenvalue is more pronounced when the effective pairing interaction is fixed at its zero-field value than when its field dependence is fully taken into account.
In contrast, when the Green functions are fixed at their zero-field values while allowing the effective pairing interaction to vary with $h_\mathrm{M}$, the superconducting eigenvalue monotonically decreases. 
This suggests that the changes in the Green functions induced by the magnetic monopole field play a crucial role in enhancing superconductivity.
We also performed the same calculations in the absence of the ASOC and found that the eigenvalue decreases monotonically with increasing $h_\mathrm{M}$. 
This result suggests that the ASOC also plays an essential role in the enhancement of superconductivity by the magnetic monopole order.

\begin{figure}[!tbp]
\centering
\includegraphics[width=0.65\columnwidth]{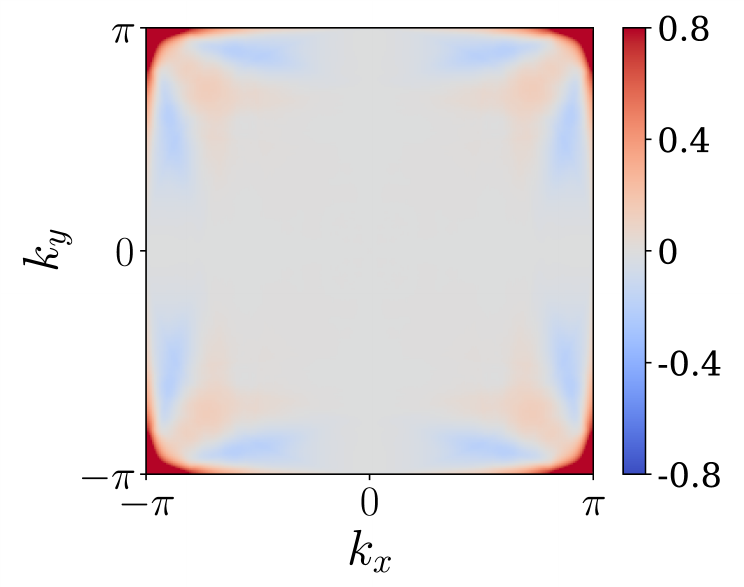}
\caption{Change in the weight of the intraband superconducting gap function in the $B_2$ representation induced by the magnetic monopole order at $\alpha=0.175$. The momentum dependence of  $W_{\mathrm{intra}}(\bm{k};h_\mathrm{M}=0.05)-W_{\mathrm{intra}}(\bm{k};h_\mathrm{M}=0.01)$ is plotted.}
\label{fig:intraband}
\end{figure}

For microscopic discussions, we consider the superconducting gap function in the band representation, which is given by
\begin{equation}
\widetilde{\Delta}(k)
=\mathcal{U}^\dagger(\k)\hat{\Delta}(k)\mathcal{U}^*(-\k),
\end{equation}
where $\mathcal{U}(\k)$ is the unitary matrix that
diagonalizes the one-body Hamiltonian.
To elucidate the origin of the enhancement of superconductivity, we focus on the intraband component of the superconducting gap function. 
The weight of the intraband gap function is evaluated by
\begin{equation}
    W_\mathrm{intra}(\bm{k})=\frac{1}{2}\sum_{\mu,\omega_n=\pm\pi T}\Tr[\widetilde{\Delta}_{\mu\mu}^\dagger(\bm{k},i\omega_n)\widetilde{\Delta}_{\mu\mu}(\bm{k},i\omega_n)],
\end{equation}
where $\mu$ labels the doubly degenerate bands.
The superconducting gap function is normalized as
\begin{equation}
\frac{1}{2N}
\sum_{\bm{k},\omega_n=\pm\pi T}
\Tr[\widetilde{\Delta}^\dagger(k)\widetilde{\Delta}(k)]
=1,
\end{equation}
where $N$ is the number of momentum points in the Brillouin zone.
As shown in Fig.~\ref{fig:intraband}, the weight of the intraband gap function increases predominantly in the vicinity of the $M$ point with increasing magnetic monopole field. 
This result suggests that molecular-field-induced modification of Bloch wave functions favors intraband pairing in the vicinity of the $M$ point.
The magnetic monopole field opens a gap at the Dirac point, thereby suppressing low-energy Cooper-pair formation. 
Nevertheless, electronic states slightly away from the Fermi energy can still contribute to pairing susceptibility\cite{chen2015Electron}. 
In the presence of spin-orbit coupling, the magnetic monopole field modifies the spin-sublattice structure of Bloch wave functions, leading to the enhanced intraband component of the predominantly inter-sublattice spin-singlet pairing.

\section{Superconducting spin susceptibility}
\label{sec:sc_response}
In this section, we calculate the magnetic susceptibility in the superconducting state using phenomenological superconducting gap functions, with the aim of interpreting the experimental results of CeRh$_2$As$_2$~\cite{ogata2023Parity,ogata2026HighField}. 
In CeRh$_2$As$_2$, two distinct superconducting phases have been observed under a magnetic field along the $c$ axis\cite{khim2021Fieldinduced,landaeta2022FieldAngle,semeniuk2023Decoupling,khanenko2025Phase}. 
Based on a theory of superconducting parity transition~\cite{yoshida2012Pairdensitya}, the low-field phase has been considered to be an even-parity spin-singlet pairing state, whereas the high-field phase is expected to be a sublattice-odd spin-singlet pairing state~\cite{LNCSC_review,khim2021Fieldinduced}. 
Theoretical calculations based on the bilayer Rashba model have predicted that the $c$-axis spin susceptibility remains unchanged below the superconducting transition temperature in the high-field odd-parity phase~\cite{maruyama2012Locally}, while it decreases in the low-field even-parity phase. 
However, recent NMR measurements have revealed a decrease in Knight shift in both the low- and high-field superconducting phases~\cite{ogata2023Parity,ogata2026HighField}, which poses a challenge to the theoretical understanding of multiple superconducting phases in CeRh$_2$As$_2$. 
A key ingredient to resolve the discrepancy could be the magnetic monopole order, which has been shown to occur in the low- and high-field superconducting phases~\cite{ogata2026HighField}. Indeed, the NMR Knight shift decreases in the high-field phase only when superconductivity coexists with magnetic order.
In the following analysis, we investigate how the magnetic monopole field affects the magnetic susceptibility in the superconducting state.

To describe a quasi-two-dimensional electronic structure 
in CeRh$_2$As$_2$, which has been suggested by band structure calculations and ARPES experiments~\cite{ishizuka2024Correlationinduced,chen2024Coexistence,Wu_ARPES_CeRh2As22024,Chen_ARPES_CeRh2As2}, we adopt tight-binding parameters $t=1$ and $t_\perp=0.26$ and a filling factor $n=1.2$, different from the previous sections. 
The other parameters are set to $T=0.001$ and $\alpha=0.225$, and we adopt a momentum mesh of $N=8192\times8192$. 

We assume a superconducting state that belongs to the $B_2$ representation. Thus, the gap function is a time-reversal-symmetry-breaking linear combination of the $B_{2u}$ and $B_{2g}$ gap functions of the $D_{4h}$ point group [see Table~\ref{tab:compatibility}].
The corresponding gap matrices are given by
\begin{align}
\hat\Delta_{B_{2u}}(\k)&=[(\cos k_y- \cos k_x)i\sigma^y]\otimes\tau^z,
\label{eq:model_triplet}\\
\hat\Delta_{B_{2g}}(\k)&=i\sigma^y\otimes[\phi_x(\k)\tau^x+\phi_y(\k)\tau^y],
\label{eq:model_singlet}\\
\phi_x(\k)&=-\sin\frac{k_x}{2}\sin\frac{k_y}{2}\cos\frac{k_x+k_y}{2},\nonumber\\
\phi_y(\k)&=-\sin\frac{k_x}{2}\sin\frac{k_y}{2}\sin\frac{k_x+k_y}{2}.
\label{eq:model_form_factors}
\end{align}
Focusing on the odd-parity-dominant superconducting state that is expected in the high-field phase of CeRh$_2$As$_2$, the gap function is modeled as
\begin{equation}
\hat\Delta_{\mathrm{SC}}(\k,T,h_{\mathrm M})
=A(T)[i\hat\Delta_{B_{2u}}(\k)+c h_{\mathrm M}\hat\Delta_{B_{2g}}(\k)],
\label{eq:bdg_gap_scale}
\end{equation}
with the mixing parameter $c$ that controls the weight of the induced even-parity gap function. 
The odd-parity $B_{2u}$ gap function is mixed with the even-parity $B_{2g}$ gap function by the magnetic monopole field $h_{\rm M}$.
The amplitude is prescribed by
\begin{equation}
A(T)=\Delta_0\tanh\!\left[1.74\sqrt{T_{\rm c}/T-1}\right],
\label{eq:gap_amplitude}
\end{equation}
for $0<T<T_{\rm c}$, and is zero above the transition temperature. We set $\Delta_0=0.005$ and $T_{\rm c}=0.01$. 

In the Nambu basis $(\bm c_\k,\bm c^\dagger_{-\k})^T$, we construct the BdG Hamiltonian as follows
\begin{equation}
\hat H_{\mathrm{BdG}}(\k)=
\begin{pmatrix}
\hat H_{\mathrm{N}}(\k)&\hat\Delta_{\mathrm{SC}}(\k)\\
\hat\Delta_{\mathrm{SC}}^\dagger(\k)&-\hat H_{\mathrm{N}}^T(-\k)
\end{pmatrix},
\label{eq:bdg_hamiltonian}
\end{equation}
where $\hat H_{\mathrm{N}}(\k)=\hat H_{0}(\k)+\hat H_{\mathrm{monopole}}$ is the normal-state Hamiltonian.
We neglect the Zeeman coupling to an external
magnetic field and focus on the effects of the
magnetic monopole molecular field and the
associated parity mixing.
The spin susceptibility in the superconducting state is calculated using the Kubo formula
\begin{equation}
 \chi_{\mathrm{SC}}^{\mu\mu}(T,h_{\mathrm M})
 =-\frac{T}{2N}\sum_{\bm k,n}
 \mathrm{Tr}\!\left[
 S_\mu\mathcal G(\bm k,i\omega_n)
 S_\mu\mathcal G(\bm k,i\omega_n)
 \right],
\label{eq:bdg_susceptibility}
\end{equation}
where $\mathcal{G}(\bm{k},i\omega_n)$ and $S_\mu=\operatorname{diag}(s_\mu,-s_\mu^T)$ are the Green function and the spin operator in Nambu space, respectively, with $s_\mu=\sigma^\mu\otimes\tau^0$.
We normalize the superconducting spin susceptibility by its normal-state value and define the ratio
\begin{equation}
R_\mu(T,h_{\mathrm M})=
\frac{\chi_{\mathrm{SC}}^{\mu\mu}(T,h_{\mathrm M})}
{\chi_{\mathrm N}^{\mu\mu}(T,h_{\mathrm M})},\qquad \mu=x,y,z.
\label{eq:response_ratio}
\end{equation}
Here, $\chi_{\mathrm N}^{\mu\mu}(T,h_{\mathrm M})$ denotes the spin susceptibility in the normal state, calculated by setting $\hat{\Delta}_\mathrm{SC}(\bm k)=0$. 

\begin{figure}[!tbp]
\centering
\includegraphics[width=0.8\columnwidth]{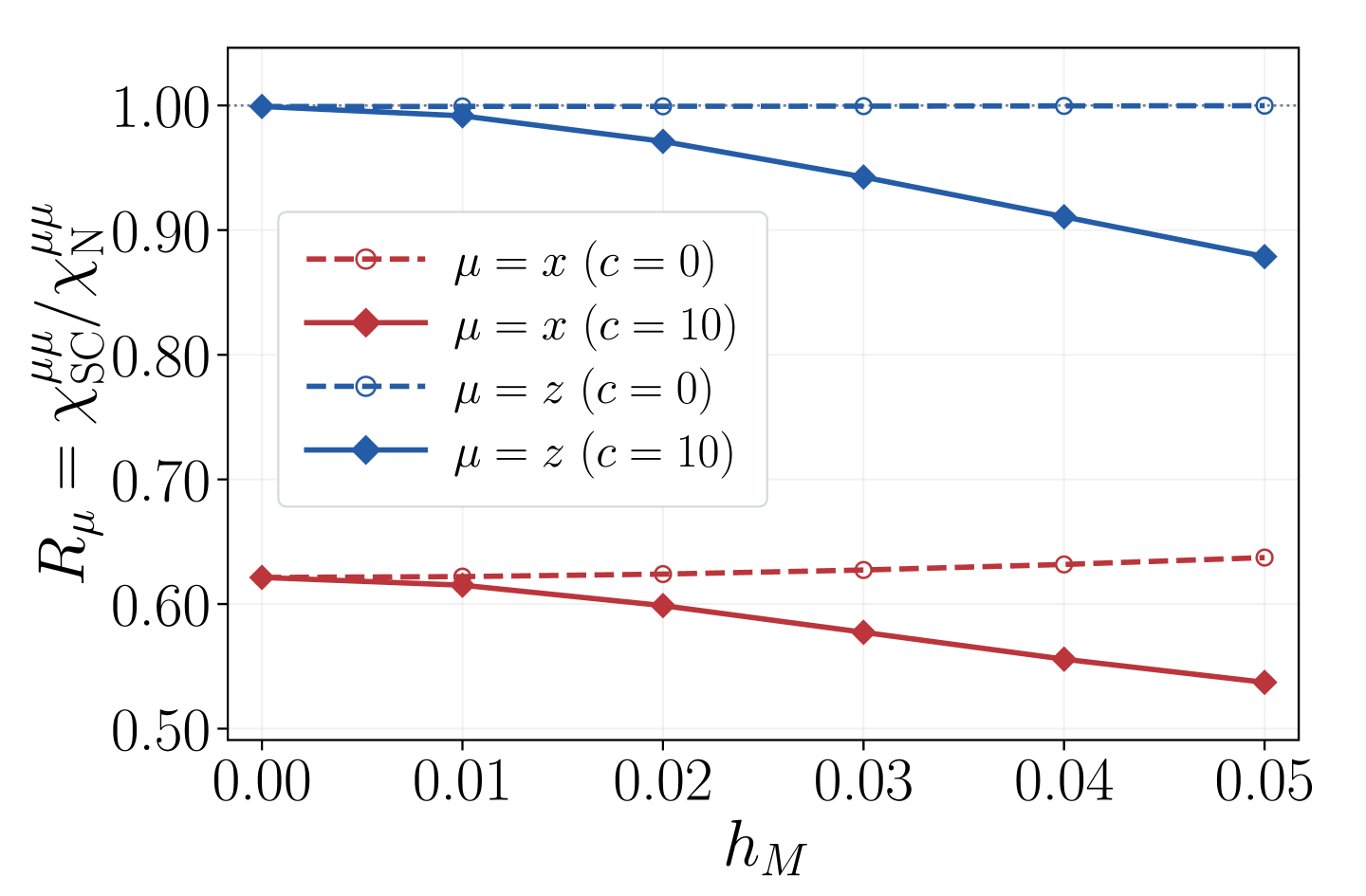}
\caption{$h_\mathrm{M}$ dependence of spin susceptibility in the superconducting state normalized by its normal-state value. 
Solid and dashed lines show the results with
($c=10$) and without ($c=0$) parity mixing,
respectively. The temperature is set to $T=0.001$ that is much lower than the transition temperature $T_{\rm c}=0.01$.}
\label{fig:sc_susceptibility}
\end{figure}

Figure~\ref{fig:sc_susceptibility} shows the magnetic monopole field $h_\mathrm{M}$ dependence of the normalized spin susceptibility in the superconducting state, $R_\mu=\chi_{\mathrm{SC}}^{\mu\mu}/\chi_{\mathrm N}^{\mu\mu}$. 
At $h_{\mathrm M}=0$, $R_x$ is substantially smaller than unity, indicating the decrease of spin susceptibility and corresponding NMR Knight shift below $T_{\rm c}$. In contrast, the spin susceptibility along the {\it c}-axis $R_z$ remains close to unity, in agreement with previous studies~\cite{maruyama2012Locally}.
The effects of the magnetic monopole order depend on the mixing parameter $c$. 
When $c=0$, the even-parity component $\hat\Delta_{B_{2g}}(\k)$ is not admixed, and $R_z$ is almost independent of $h_{\mathrm M}$, while $R_x$ increases slightly.
In contrast, both $R_x$ and $R_z$ decrease with increasing $h_{\mathrm M}$ for $c=10$.
These results indicate that the admixture of the even-parity component in the gap function reduces the spin susceptibility below $T_{\rm c}$.
Supposing that the magnetic monopole order coexists with odd-parity superconductivity in a certain region of the high-field superconducting phase of CeRh$_2$As$_2$, the reduction in the NMR Knight shift may be at least partially attributed to parity mixing induced by the magnetic monopole field.

\section{Summary and discussion}
\label{sec:summary}
In this study, we investigated multipole fluctuations and superconductivity in a bilayer Rashba--Hubbard model. 
In particular, we clarified the effects of the magnetic monopole order on superconductivity using the random phase approximation and the linearized Eliashberg equation. 

In the absence of magnetic monopole order, our model exhibits a Dirac band crossing at the $M$ point. 
When the Fermi level is located at the Dirac point, uniform magnetic-monopole fluctuations are dominant, partly because of the quantum geometry of the Dirac electrons.
As shown in Appendix~\ref{sec:geometry}, quantum-geometric effects favor uniform magnetic monopole fluctuations by suppressing the susceptibility at finite wave vectors.
The magnetic monopole order suppresses these fluctuations through the opening of a gap at the Dirac point and the modification of Bloch wave functions.

The parity of superconductivity is well defined in the absence of the magnetic monopole order because the global inversion symmetry is preserved in the bilayer Rashba--Hubbard model, and the leading superconducting instability depends on the strength of spin-orbit coupling. For our choice of tight-binding parameters, the even-parity $B_{2g}$ state is favored in the weak spin-orbit coupling region, whereas the odd-parity $B_{2u}$ state is stable in the strong spin-orbit coupling region.
The stabilization of odd-parity superconductivity in the strong spin-orbit coupling regime is consistent with the previous study of a similar model~\cite{ishizuka2018Oddparity}. 
However, the leading superconducting instability
in our model belongs to the $B_{2u}$ representation,
whereas Ref.~\onlinecite{ishizuka2018Oddparity} obtained the
$B_{1u}$ superconducting state. This difference may originate from the different momentum dependence of the ASOC, location of the Fermi level, and the resulting magnetic multipole fluctuations. In particular, the Fermi level in our model is located at the nonsymmorphic Dirac band crossing, and the longitudinal magnetic monopole fluctuations are dominant in the parameter regime considered here. 
These features may play an essential role in selecting the $B_{2u}$ state among competing odd-parity superconducting states.

The magnetic monopole order affects superconductivity through symmetry reduction and modifications of electronic structure and multipole fluctuations. Simultaneous breaking of inversion and time-reversal symmetries allows even- and odd-parity pairing components to mix with a relative phase of $\pi/2$, analogously to monopole superconductivity~\cite{chazono2023Piezoelectric}. In the odd-parity-dominant regime, the magnetic monopole field induces an even-parity spin-singlet pairing component through this symmetry reduction. Although superconductivity is monotonically suppressed with increasing magnetic monopole field, the suppression is moderate compared to the suppression of magnetic fluctuations. This robustness may be partly attributed to the significant parity mixing in the superconducting gap function.

In the even-parity-dominant superconducting state, we found a parameter region in which the magnetic monopole field enhances superconductivity.
This result contrasts with conventional cases where superconductivity is suppressed by magnetic order. 
Our analysis suggests that the counterintuitive enhancement originates from the increase in intraband pairing due to the modification of Bloch wave functions near the Dirac band crossing. 
A similar mechanism has been proposed for reentrant superconductivity in UTe$_2$, where the interplay of a Zeeman field and spin-orbit coupling enhances intraband pairing in an inter-sublattice spin-triplet pairing state~\cite{lee2026Reentrant}.
In contrast, the enhancement of superconductivity in our model occurs for a predominantly inter-sublattice spin-singlet pairing state under a magnetic monopole order.
These studies highlight the importance of the spin-sublattice structure of Bloch wave functions in the enhancement of superconductivity by magnetism.

The results summarized above suggest the stability of superconductivity against the magnetic monopole order even when the band gap opens and magnetic fluctuations are suppressed. An enhancement of superconductivity due to reconstruction of Bloch wave functions and pairing gap functions may also be relevant to the coexistence of magnetic monopole order and superconductivity in CeRh$_2$As$_2$~\cite{ogata2023Parity,ogata2024Appearance,kibune2022Observation,ogata2026HighField}.
To verify consistency with NMR experiments on CeRh$_2$As$_2$, we also calculated the spin susceptibility in the superconducting state. 
By assuming phenomenological superconducting order parameters and adopting hopping parameters that reproduce the quasi-two-dimensional electronic structure of CeRh$_2$As$_2$, we demonstrated that the parity mixing induced by the magnetic monopole field leads to a reduction in the $c$-axis spin susceptibility in a predominantly odd-parity superconducting state. 
This finding provides a possible interpretation of the NMR Knight shift measurements in the
high-field superconducting phase of
CeRh$_2$As$_2$~\cite{ogata2023Parity,ogata2026HighField}, provided that the magnetic monopole order coexists with superconductivity in this phase.

In this work, we investigated a representative model for locally noncentrosymmetric systems that host Dirac band crossings and exhibit even- and odd-parity superconductivity. For simplicity of analysis, some features of strongly correlated electron systems are phenomenologically treated. For example, magnetic order was phenomenologically introduced into the Hamiltonian through the molecular field, and heavy fermion physics inherent in CeRh$_2$As$_2$ is not microscopically described. Clarification of these aspects is an important issue for future studies. Nevertheless, this study highlights an intriguing interplay between topological bands and odd-parity multipole order in superconducting phenomena. 
\begin{acknowledgments}
The authors thank K. Nogaki, S. Ogata, S. Kitagawa, and K. Ishida for fruitful discussions.
This work was supported by JSPS
KAKENHI (Grant Numbers JP24KJ1489, JP23K17353, JP24K21530, JP24H00007, JP25K24473, JP25H01249, 
JP26H02016, JP26K25627).
The authors used ChatGPT (OpenAI), GPT-6 Sol, to assist with some numerical calculations and the preparation of the manuscript.
\end{acknowledgments}
\appendix
\section{Quantum-geometric contributions to multipole susceptibility}
\label{sec:geometry}
This appendix provides an auxiliary analysis of the bare multipole susceptibility. Let $E_\mu(\k)$ and $\ket{u_\mu(\k)}$ be eigenvalues and eigenvectors of the one-body Hamiltonian. 
The multipole susceptibility can be decomposed into a contribution arising from the band dispersion and a contribution originating from the Bloch wave functions by using
\begin{align}
W_{\mu\nu}^{\xi\eta}(\k,\q)&=
\bra{u_\nu(\k+\q)}O^\xi\ket{u_\mu(\k)}\nonumber\\
&\quad\times\bra{u_\mu(\k)}O^\eta\ket{u_\nu(\k+\q)},
\label{eq:matrix_elements}\\
L_{\mu\nu}(\k,\q)&=
\frac{f[E_\mu(\k)]-f[E_\nu(\k+\q)]}{E_\nu(\k+\q)-E_\mu(\k)},
\label{eq:lindhard}
\end{align}
where $f(E)$ is the Fermi distribution function.
In the coincident-energy limit, the Lindhard
factor is reduced to $-f'(E)$.
The total bare susceptibility and its band reference are
\begin{align}
\chi_{\mathrm{total}}^{0,\xi\eta}(\q)&=\frac1N\sum_{\k,\mu,\nu}
W_{\mu\nu}^{\xi\eta}(\k,\q)L_{\mu\nu}(\k,\q),
\label{eq:chi_band}\\
\chi_{\mathrm{band}}^{0,\xi\eta}(\q)&=\frac1N\sum_{\k,\mu,\nu}
W_{\mu\nu}^{\xi\eta}(\k,\boldsymbol0)L_{\mu\nu}(\k,\q).
\label{eq:chi_band_reference}
\end{align}
Only the matrix-element factor is replaced by its $\q=0$ value in the second expression; the Lindhard factor retains its full $\q$ dependence. This comparison diagnoses the role of the momentum dependence of Bloch wave functions at fixed band dispersion. 
Because the momentum dependence of Bloch wave functions gives rise to a geometric structure in momentum space, its role is regarded as the quantum-geometric contribution to magnetic wave-vector selection as discussed in earlier work~\cite{Kitamura2024Geometry,kitamura2026Quantuma,Heinsdorf2025,Kudo2026OddParity,Nogaki2026Monopole,oh2026Magnetica,shimizu2026Magnetic,kitamura2026Quantum} and can be quantified by using the quantum geometric tensor in some cases~\cite{Kitamura2024Geometry,kitamura2026Quantuma,Kudo2026OddParity,kitamura2026Quantum}.

\begin{figure}[!b]
\centering
\includegraphics[width=\columnwidth]{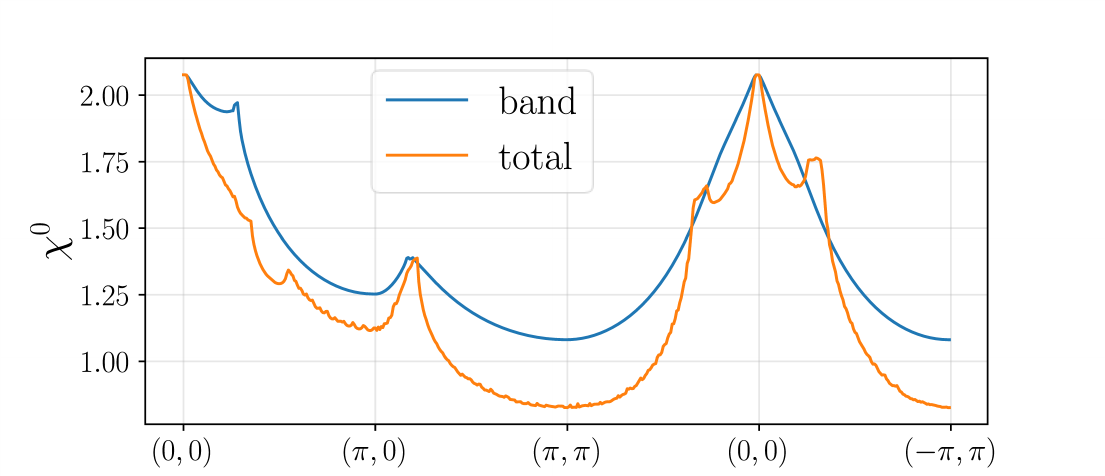}
\caption{Comparison of the full bare magnetic monopole susceptibility $\chi_{\mathrm{total}}^{(0)}(\q)$ and the band reference $\chi_{\mathrm{band}}^{(0)}(\q)$, calculated using Eqs.~\eqref{eq:chi_band}
and \eqref{eq:chi_band_reference}, respectively.
We set $\alpha=0.225$, $h_{\mathrm M}=0$, $T=0.001$, and $N=256^2$.}
\label{fig:geometry}
\end{figure}

Figure~\ref{fig:geometry} shows $\chi_{\mathrm{total}}^{(0)}(\q)$ and $\chi_{\mathrm{band}}^{(0)}(\q)$ for magnetic monopole susceptibility $O^\xi=O^\eta=\sigma^z \otimes \tau^z$ in our model. 
By definition, $\chi_{\mathrm{total}}^{(0)}(\q)$ and $\chi_{\mathrm{band}}^{(0)}(\q)$
coincide at $\q=0$. 
The contribution of Bloch wave functions suppresses fluctuations at finite momenta, thereby enhancing the relative dominance of ferroic monopole fluctuations at $\bm{q}=0$. In contrast to previous studies~\cite{Kitamura2024Geometry,kitamura2026Quantuma,Kudo2026OddParity,Nogaki2026Monopole,oh2026Magnetica,shimizu2026Magnetic}, the position of the peak of susceptibility is not changed by quantum geometry. However, the curvature of susceptibility at $\q=0$ is pronounced due to quantum geometry as in the cases of quantum-geometric ferromagnetism~\cite{Kitamura2024Geometry,kitamura2026Quantuma,kitamura2026Quantum}, altermagnetism~\cite{Heinsdorf2025}, and odd-parity multipole magnetism~\cite{Kudo2026OddParity}.

\bibliography{ref}

@article{watanabe2022,
  title = {Nonreciprocal optical response in parity-breaking superconductors},
  author = {Watanabe, Hikaru and Daido, Akito and Yanase, Youichi},
  journal = {Phys. Rev. B},
  volume = {105},
  issue = {2},
  pages = {024308},
  numpages = {27},
  year = {2022},
  month = {Jan},
  publisher = {American Physical Society},
  doi = {10.1103/PhysRevB.105.024308},
  url = {https://link.aps.org/doi/10.1103/PhysRevB.105.024308}
}

@article{sumita2017,
  title = {Multipole Superconductivity in Nonsymmorphic ${\mathrm{Sr}}_{2}{\mathrm{IrO}}_{4}$},
  author = {Sumita, Shuntaro and Nomoto, Takuya and Yanase, Youichi},
  journal = {Phys. Rev. Lett.},
  volume = {119},
  issue = {2},
  pages = {027001},
  numpages = {6},
  year = {2017},
  month = {Jul},
  publisher = {American Physical Society},
  doi = {10.1103/PhysRevLett.119.027001},
  url = {https://link.aps.org/doi/10.1103/PhysRevLett.119.027001}
}

@article{Wu_ARPES_CeRh2As22024,
doi = {10.1088/0256-307X/41/9/097403},
url = {https://doi.org/10.1088/0256-307X/41/9/097403},
year = {2024},
month = {sep},
publisher = {Chinese Physical Society and IOP Publishing Ltd},
volume = {41},
number = {9},
pages = {097403},
author = {Wu, Yi and Zhang, Yongjun and Ju, Sailong and Hu, Yong and Huang, Yanen and Zhang, Yanan and Zhang, Huali and Zheng, Hao and Yang, Guowei and Eljaouhari, Evrard-Ouicem and Song, Baopeng and C. Plumb, Nicholas and Steglich, Frank and Shi, Ming and Zwicknagl, Gertrud and Cao, Chao and Yuan, Huiqiu and Liu, Yang},
title = {Fermi Surface Nesting with Heavy Quasiparticles in the Locally Noncentrosymmetric Superconductor CeRh2As2},
journal = {Chinese Physics Letters}
}

@article{Chen_ARPES_CeRh2As2,
  title = {Exploring possible Fermi surface nesting and the nature of heavy quasiparticles in the spin-triplet superconductor candidate ${\mathrm{CeRh}}_{2}{\mathrm{As}}_{2}$},
  author = {Chen, Bo and Liu, Hao and Wu, Qi-Yi and Zhang, Chen and Ye, Xue-Qing and Zhao, Yin-Zou and Song, Jiao-Jiao and Tian, Xin-Yi and Tan, Ba-Lei and Liu, Zheng-Tai and Ye, Mao and Chen, Zhen-Hua and Huang, Yao-Bo and Shen, Da-Wei and Yuan, Ya-Hua and He, Jun and Duan, Yu-Xia and Meng, Jian-Qiao},
  journal = {Phys. Rev. B},
  volume = {110},
  issue = {4},
  pages = {L041120},
  numpages = {7},
  year = {2024},
  month = {Jul},
  publisher = {American Physical Society},
  doi = {10.1103/PhysRevB.110.L041120},
  url = {https://link.aps.org/doi/10.1103/PhysRevB.110.L041120}
}

@article{watanabe2018,
  title = {Group-theoretical classification of multipole order: Emergent responses and candidate materials},
  author = {Watanabe, Hikaru and Yanase, Youichi},
  journal = {Phys. Rev. B},
  volume = {98},
  issue = {24},
  pages = {245129},
  numpages = {24},
  year = {2018},
  month = {Dec},
  publisher = {American Physical Society},
  doi = {10.1103/PhysRevB.98.245129},
  url = {https://link.aps.org/doi/10.1103/PhysRevB.98.245129}
}

@article{watanabe2017,
  title = {Magnetic hexadecapole order and magnetopiezoelectric metal state in ${\mathbf{Ba}}_{1\ensuremath{-}x}{\mathbf{K}}_{x}{\mathbf{Mn}}_{2}{\mathbf{As}}_{2}$},
  author = {Watanabe, Hikaru and Yanase, Youichi},
  journal = {Phys. Rev. B},
  volume = {96},
  issue = {6},
  pages = {064432},
  numpages = {18},
  year = {2017},
  month = {Aug},
  publisher = {American Physical Society},
  doi = {10.1103/PhysRevB.96.064432},
  url = {https://link.aps.org/doi/10.1103/PhysRevB.96.064432}
}

@article{Heinsdorf2025,
  title = {Altermagnetic instabilities from quantum geometry},
  author = {Heinsdorf, Niclas},
  journal = {Phys. Rev. B},
  volume = {111},
  issue = {17},
  pages = {174407},
  numpages = {8},
  year = {2025},
  month = {May},
  publisher = {American Physical Society},
  doi = {10.1103/PhysRevB.111.174407},
  url = {https://link.aps.org/doi/10.1103/PhysRevB.111.174407}
}

@article{LNCSC_review,
   author = "Fischer, Mark H. and Sigrist, Manfred and Agterberg, Daniel F. and Yanase, Youichi",
   title = "Superconductivity and Local Inversion-Symmetry Breaking", 
   journal= "Annual Review of Condensed Matter Physics",
   year = "2023",
   volume = "14",
   number = "Volume 14, 2023",
   pages = "153-172",
   doi = "10.1146/annurev-conmatphys-040521-042511",
   url = "https://www.annualreviews.org/content/journals/10.1146/annurev-conmatphys-040521-042511",
   publisher = "Annual Reviews",
   issn = "1947-5462",
   type = "Journal Article",
  }

@article{ishizuka2018Oddparity,
  title = {Odd-Parity Multipole Fluctuation and Unconventional Superconductivity in Locally Noncentrosymmetric Crystal},
  author = {Ishizuka, Jun and Yanase, Youichi},
  year = {2018},
  month = dec,
  journal = {Phys. Rev. B},
  volume = {98},
  number = {22},
  pages = {224510},
  publisher = {American Physical Society},
  doi = {10.1103/PhysRevB.98.224510},
  urldate = {2024-05-24}
}

@article{Sumita2016Multipole,
  author = {Sumita, Shuntaro and Yanase, Youichi},
  title = {Superconductivity in magnetic multipole states},
  journal = {Phys. Rev. B},
  volume = {93},
  pages = {224507},
  year = {2016},
  doi = {10.1103/PhysRevB.93.224507}
}

@misc{Kudo2026OddParity,
  author = {Kudo, Kanta and Yanase, Youichi},
  title = {Odd-parity magnetism by quantum geometry},
  year = {2026},
  eprint = {2505.20907},
  archivePrefix = {arXiv},
  primaryClass = {cond-mat.str-el},
  note = {Version 2; first submitted in 2025},
  doi = {10.48550/arXiv.2505.20907},
  url = {https://arxiv.org/abs/2505.20907v2}
}

@article{Nogaki2026Monopole,
  author = {Nogaki, Kosuke and Yanase, Youichi},
  title = {Quantum geometric magnetic monopole and two-phase
           superconductivity in {CeRh$_2$As$_2$}},
  journal = {Phys. Rev. B},
  volume = {113},
  pages = {214506},
  year = {2026},
  doi = {10.1103/csmg-nkn1}
}

@article{Kitamura2024Geometry,
  author = {Kitamura, Taisei and Daido, Akito and Yanase, Youichi},
  title = {Spin-Triplet Superconductivity from Quantum-Geometry-Induced
           Ferromagnetic Fluctuation},
  journal = {Phys. Rev. Lett.},
  volume = {132},
  pages = {036001},
  year = {2024},
  doi = {10.1103/PhysRevLett.132.036001}
}

@article{shimizu2026Magnetic,
  title = {Magnetic Fluctuations Driven by Quantum Geometry},
  author = {Shimizu, Makoto and Oh, Chang-guen and Yanase, Youichi},
  year = {2026},
  month = oct,
  journal = {Phys. Rev. B},
  volume = {114},
  number = {23},
  pages = {235106},
  publisher = {American Physical Society},
  doi = {10.1103/k3b1-mbqp},
  urldate = {2026-10-28}
}

@misc{oh2026Quantum,
  title = {Quantum Geometry and {{RKKY}} in Flat Bands},
  author = {Oh, Chang-geun and Shimizu, Makoto and Yanase, Youichi and Murakami, Shuichi},
  year = {2026},
  month = aug,
  number = {arXiv:2608.01363},
  eprint = {2608.01363},
  primaryclass = {cond-mat.str-el},
  publisher = {arXiv},
  doi = {10.48550/arXiv.2608.01363},
  urldate = {2026-10-28},
  archiveprefix = {arXiv}
}

@article{oh2026Magnetica,
  title = {Magnetic phase transitions driven by quantum geometry},
  author = {Oh, Chang-geun and Kitamura, Taisei and Daido, Akito and Rhim, Jun-Won and Yanase, Youichi},
  journal = {Phys. Rev. Res.},
  volume = {8},
  issue = {2},
  pages = {023096},
  numpages = {9},
  year = {2026},
  month = {Apr},
  publisher = {American Physical Society},
  doi = {10.1103/5fks-rrvg},
  url = {https://link.aps.org/doi/10.1103/5fks-rrvg}
}

@article{kitamura2026Quantum,
  title = {Quantum Geometry in Correlated Electron Phases: {{From}} Flatband to Dispersive Band},
  shorttitle = {Quantum Geometry in Correlated Electron Phases},
  author = {Kitamura, Taisei and Daido, Akito and Yanase, Youichi},
  year = {2026},
  month = mar,
  journal = {Appl. Phys. Lett.},
  volume = {128},
  number = {13},
  pages = {130501},
  issn = {0003-6951},
  doi = {10.1063/5.0319517},
  urldate = {2026-10-28}
}

@article{kitamura2026QuantumGeometryDriven,
  title = {Quantum-{{Geometry-Driven Exact Ferromagnetic Ground State}} in a {{Nearly Flat Band}}},
  author = {Kitamura, Taisei and Nakai, Hiroki and Katsura, Hosho and Arita, Ryotaro},
  year = {2026},
  month = sep,
  journal = {Phys. Rev. Lett.},
  volume = {137},
  number = {12},
  pages = {126502},
  publisher = {American Physical Society},
  doi = {10.1103/kwpk-y73m},
  urldate = {2026-10-28}
}

@article{kitamura2026Quantuma,
  title = {Quantum {{Geometric Ferromagnetism}} by {{Singular Saddle Point}}},
  author = {Kitamura, Taisei and Nakai, Hiroki and Daido, Akito and Yanase, Youichi},
  year = 2026,
  month = dec,
  journal = {Phys. Rev. Lett.},
  volume = {137},
  number = {23},
  pages = {236502},
  publisher = {American Physical Society},
  doi = {10.1103/3mf9-nnt3},
  urldate = {2026-12-09}
}

@article{chazono2023Piezoelectric,
  title = {Piezoelectric Effect and Diode Effect in Anapole and Monopole Superconductors},
  author = {Chazono, Michiya and Kanasugi, Shota and Kitamura, Taisei and Yanase, Youichi},
  year = {2023},
  month = jun,
  journal = {Phys. Rev. B},
  volume = {107},
  number = {21},
  pages = {214512},
  publisher = {American Physical Society},
  doi = {10.1103/PhysRevB.107.214512},
  urldate = {2026-11-07}
}

@article{scalapino1986wave,
  title = {\$d\$-Wave Pairing near a Spin-Density-Wave Instability},
  author = {Scalapino, D. J. and Loh, E. and Hirsch, J. E.},
  year = {1986},
  month = dec,
  journal = {Phys. Rev. B},
  volume = {34},
  number = {11},
  pages = {8190--8192},
  publisher = {American Physical Society},
  doi = {10.1103/PhysRevB.34.8190},
  urldate = {2026-11-09}
}

@article{yanase2003Theory,
  title = {Theory of Superconductivity in Strongly Correlated Electron Systems},
  author = {Yanase, Yoichi and Jujo, Takanobu and Nomura, Takuji and Ikeda, Hiroaki and Hotta, Takashi and Yamada, Kosaku},
  year = {2003},
  month = nov,
  journal = {Physics Reports},
  volume = {387},
  number = {1},
  pages = {1--149},
  issn = {0370-1573},
  doi = {10.1016/j.physrep.2003.07.002},
  urldate = {2025-04-23}
}

@article{wallerberger2023sparseir,
  title = {Sparse-Ir: {{Optimal}} Compression and Sparse Sampling of Many-Body Propagators},
  shorttitle = {Sparse-Ir},
  author = {Wallerberger, Markus and Badr, Samuel and Hoshino, Shintaro and Huber, Sebastian and Kakizawa, Fumiya and Koretsune, Takashi and Nagai, Yuki and Nogaki, Kosuke and Nomoto, Takuya and Mori, Hitoshi and Otsuki, Junya and Ozaki, Soshun and Plaikner, Thomas and Sakurai, Rihito and Vogel, Constanze and Witt, Niklas and Yoshimi, Kazuyoshi and Shinaoka, Hiroshi},
  year = {2023},
  month = feb,
  journal = {SoftwareX},
  volume = {21},
  pages = {101266},
  issn = {2352-7110},
  doi = {10.1016/j.softx.2022.101266},
  urldate = {2025-04-23}
}

@article{li2020Sparse,
  title = {Sparse Sampling Approach to Efficient Ab Initio Calculations at Finite Temperature},
  author = {Li, Jia and Wallerberger, Markus and Chikano, Naoya and Yeh, Chia-Nan and Gull, Emanuel and Shinaoka, Hiroshi},
  year = {2020},
  month = jan,
  journal = {Phys. Rev. B},
  volume = {101},
  number = {3},
  pages = {035144},
  publisher = {American Physical Society},
  doi = {10.1103/PhysRevB.101.035144},
  urldate = {2026-11-10}
}

@article{shinaoka2017Compressing,
  title = {Compressing {{Green}}'s Function Using Intermediate Representation between Imaginary-Time and Real-Frequency Domains},
  author = {Shinaoka, Hiroshi and Otsuki, Junya and Ohzeki, Masayuki and Yoshimi, Kazuyoshi},
  year = {2017},
  month = jul,
  journal = {Phys. Rev. B},
  volume = {96},
  number = {3},
  pages = {035147},
  publisher = {American Physical Society},
  doi = {10.1103/PhysRevB.96.035147},
  urldate = {2026-11-10}
}

@article{ogata2023Parity,
  title = {Parity {{Transition}} of {{Spin-Singlet Superconductivity Using Sublattice Degrees}} of {{Freedom}}},
  author = {Ogata, Shiki and Kitagawa, Shunsaku and Kinjo, Katsuki and Ishida, Kenji and Brando, Manuel and Hassinger, Elena and Geibel, Christoph and Khim, Seunghyun},
  year = 2023,
  month = apr,
  journal = {Phys. Rev. Lett.},
  volume = {130},
  number = {16},
  pages = {166001},
  publisher = {American Physical Society},
  doi = {10.1103/PhysRevLett.130.166001},
  urldate = {2026-11-23}
}

@article{kibune2022Observation,
  title = {Observation of {{Antiferromagnetic Order}} as {{Odd-Parity Multipoles}} inside the {{Superconducting Phase}} in \$\textbraceleft\textbackslash mathrm\textbraceleft{{CeRh}}\textbraceright\textbraceright\_\textbraceleft 2\textbraceright\textbraceleft\textbackslash mathrm\textbraceleft{{As}}\textbraceright\textbraceright\_\textbraceleft 2\textbraceright\$},
  author = {Kibune, Mayu and Kitagawa, Shunsaku and Kinjo, Katsuki and Ogata, Shiki and Manago, Masahiro and Taniguchi, Takanori and Ishida, Kenji and Brando, Manuel and Hassinger, Elena and Rosner, Helge and Geibel, Christoph and Khim, Seunghyun},
  year = 2022,
  month = feb,
  journal = {Phys. Rev. Lett.},
  volume = {128},
  number = {5},
  pages = {057002},
  publisher = {American Physical Society},
  doi = {10.1103/PhysRevLett.128.057002},
  urldate = {2026-11-23}
}

@article{ogata2024Appearance,
  title = {Appearance of \$c\$-Axis Magnetic Moment in Odd-Parity Antiferromagnetic State in \$\textbraceleft\textbackslash mathrm\textbraceleft{{CeRh}}\textbraceright\textbraceright\_\textbraceleft 2\textbraceright\textbraceleft\textbackslash mathrm\textbraceleft{{As}}\textbraceright\textbraceright\_\textbraceleft 2\textbraceright\$ Revealed by \$\textasciicircum\textbraceleft 75\textbraceright\textbackslash mathrm\textbraceleft{{As}}\textbraceright\$-{{NMR}}},
  author = {Ogata, Shiki and Kitagawa, Shunsaku and Kinjo, Katsuki and Ishida, Kenji and Brando, Manuel and Hassinger, Elena and Geibel, Christoph and Khim, Seunghyun},
  year = 2024,
  month = dec,
  journal = {Phys. Rev. B},
  volume = {110},
  number = {21},
  pages = {214509},
  publisher = {American Physical Society},
  doi = {10.1103/PhysRevB.110.214509},
  urldate = {2026-11-23}
}

@article{khim2025Coexistence,
  title = {Coexistence of Local Magnetism and Superconductivity in the Heavy-Fermion Compound \$\textbraceleft\textbackslash mathrm\textbraceleft{{CeRh}}\textbraceright\textbraceright\_\textbraceleft 2\textbraceright\textbraceleft\textbackslash mathrm\textbraceleft{{As}}\textbraceright\textbraceright\_\textbraceleft 2\textbraceright\$ Revealed by \$\textbackslash ensuremath\textbraceleft\textbackslash mu\textbraceright\textbackslash mathrm\textbraceleft{{SR}}\textbraceright\$ Studies},
  author = {Khim, Seunghyun and Stockert, Oliver and Brando, Manuel and Geibel, Christoph and Baines, Chirstopher and Hicken, Thomas J. and Luetkens, Hubertus and Das, Debarchan and Shiroka, Toni and Guguchia, Zurab and Scheuermann, Robert},
  year = 2025,
  month = mar,
  journal = {Phys. Rev. B},
  volume = {111},
  number = {11},
  pages = {115134},
  publisher = {American Physical Society},
  doi = {10.1103/PhysRevB.111.115134},
  urldate = {2026-11-23}
}

@article{chajewski2024Discoverya,
  title = {Discovery of {{Magnetic Phase Transitions}} in {{Heavy-Fermion Superconductor}} \$\textbraceleft\textbackslash mathrm\textbraceleft{{CeRh}}\textbraceright\textbraceright\_\textbraceleft 2\textbraceright\textbraceleft\textbackslash mathrm\textbraceleft{{As}}\textbraceright\textbraceright\_\textbraceleft 2\textbraceright\$},
  author = {Chajewski, Grzegorz and Kaczorowski, Dariusz},
  year = 2024,
  month = feb,
  journal = {Phys. Rev. Lett.},
  volume = {132},
  number = {7},
  pages = {076504},
  publisher = {American Physical Society},
  doi = {10.1103/PhysRevLett.132.076504},
  urldate = {2026-11-23}
}

@article{khim2021Fieldinduced,
  title = {Field-Induced Transition within the Superconducting State of {{CeRh2As2}}},
  author = {Khim, S. and Landaeta, J. F. and Banda, J. and Bannor, N. and Brando, M. and Brydon, P. M. R. and Hafner, D. and K{\"u}chler, R. and {Cardoso-Gil}, R. and Stockert, U. and Mackenzie, A. P. and Agterberg, D. F. and Geibel, C. and Hassinger, E.},
  year = 2021,
  month = aug,
  journal = {Science},
  volume = {373},
  number = {6558},
  pages = {1012--1016},
  publisher = {American Association for the Advancement of Science},
  doi = {10.1126/science.abe7518},
  urldate = {2026-11-23}
}

@article{landaeta2022FieldAngle,
  title = {Field-{{Angle Dependence Reveals Odd-Parity Superconductivity}} in \$\textbraceleft\textbackslash mathrm\textbraceleft{{CeRh}}\textbraceright\textbraceright\_\textbraceleft 2\textbraceright\textbraceleft\textbackslash mathrm\textbraceleft{{As}}\textbraceright\textbraceright\_\textbraceleft 2\textbraceright\$},
  author = {Landaeta, J. F. and Khanenko, P. and Cavanagh, D. C. and Geibel, C. and Khim, S. and Mishra, S. and Sheikin, I. and Brydon, P. M. R. and Agterberg, D. F. and Brando, M. and Hassinger, E.},
  year = 2022,
  month = jul,
  journal = {Phys. Rev. X},
  volume = {12},
  number = {3},
  pages = {031001},
  publisher = {American Physical Society},
  doi = {10.1103/PhysRevX.12.031001},
  urldate = {2026-11-23}
}

@article{semeniuk2023Decoupling,
  title = {Decoupling Multiphase Superconductivity from Normal State Ordering in \$\textbraceleft\textbackslash mathrm\textbraceleft{{CeRh}}\textbraceright\textbraceright\_\textbraceleft 2\textbraceright\textbraceleft\textbackslash mathrm\textbraceleft{{As}}\textbraceright\textbraceright\_\textbraceleft 2\textbraceright\$},
  author = {Semeniuk, K. and Hafner, D. and Khanenko, P. and L{\"u}hmann, T. and Banda, J. and Landaeta, J. F. and Geibel, C. and Khim, S. and Hassinger, E. and Brando, M.},
  year = 2023,
  month = jun,
  journal = {Phys. Rev. B},
  volume = {107},
  number = {22},
  pages = {L220504},
  publisher = {American Physical Society},
  doi = {10.1103/PhysRevB.107.L220504},
  urldate = {2026-11-23}
}

@article{khanenko2025Phase,
  title = {Phase Diagram of \$\textbraceleft\textbackslash text\textbraceleft{{CeRh}}\textbraceright\textbraceright\_\textbraceleft 2\textbraceright\textbraceleft\textbackslash text\textbraceleft{{As}}\textbraceright\textbraceright\_\textbraceleft 2\textbraceright\$ for Out-of-Plane Magnetic Field},
  author = {Khanenko, P. and Landaeta, J. F. and Ruet, S. and L{\"u}hmann, T. and Semeniuk, K. and Pelly, M. and Rost, A. W. and Chajewski, G. and Kaczorowski, D. and Geibel, C. and Khim, S. and Hassinger, E. and Brando, M.},
  year = 2025,
  month = aug,
  journal = {Phys. Rev. B},
  volume = {112},
  number = {6},
  pages = {L060501},
  publisher = {American Physical Society},
  doi = {10.1103/gt54-tvc2},
  urldate = {2026-11-23}
}

@article{yoshida2012Pairdensitya,
  title = {Pair-Density Wave States through Spin-Orbit Coupling in Multilayer Superconductors},
  author = {Yoshida, Tomohiro and Sigrist, Manfred and Yanase, Youichi},
  year = 2012,
  month = oct,
  journal = {Phys. Rev. B},
  volume = {86},
  number = {13},
  pages = {134514},
  publisher = {American Physical Society},
  doi = {10.1103/PhysRevB.86.134514},
  urldate = {2026-11-23}
}

@article{amin2024Kramers,
  title = {Kramers' Degenerate Magnetism and Superconductivity},
  author = {Amin, Adil and Wu, Hao and Shishidou, Tatsuya and Agterberg, Daniel F.},
  year = 2024,
  month = jan,
  journal = {Phys. Rev. B},
  volume = {109},
  number = {2},
  pages = {024502},
  publisher = {American Physical Society},
  doi = {10.1103/PhysRevB.109.024502},
  urldate = {2026-11-23}
}

@article{aoki2019Reviewa,
  title = {Review of {{U}}-Based {{Ferromagnetic Superconductors}}: {{Comparison}} between {{UGe2}}, {{URhGe}}, and {{UCoGe}}},
  shorttitle = {Review of {{U}}-Based {{Ferromagnetic Superconductors}}},
  author = {Aoki, Dai and Ishida, Kenji and Flouquet, Jacques},
  year = 2019,
  month = feb,
  journal = {J. Phys. Soc. Jpn.},
  volume = {88},
  number = {2},
  pages = {022001},
  publisher = {The Physical Society of Japan},
  issn = {0031-9015},
  doi = {10.7566/JPSJ.88.022001},
  urldate = {2026-11-23}
}

@article{mito2003Coexistence,
  title = {Coexistence of {{Antiferromagnetism}} and {{Superconductivity}} near the {{Quantum Criticality}} of the {{Heavy-Fermion Compound}} \$\textbraceleft\textbackslash mathrm\textbraceleft{{C}}\textbraceright\textbackslash mathrm\textbraceleft e\textbraceright\textbackslash mathrm\textbraceleft{{R}}\textbraceright\textbackslash mathrm\textbraceleft h\textbraceright\textbackslash mathrm\textbraceleft{{I}}\textbraceright\textbackslash mathrm\textbraceleft n\textbraceright\textbraceright\_\textbraceleft 5\textbraceright\$},
  author = {Mito, T. and Kawasaki, S. and Kawasaki, Y. and -q. Zheng, G. and Kitaoka, Y. and Aoki, D. and Haga, Y. and {\=O}nuki, Y.},
  year = 2003,
  month = feb,
  journal = {Phys. Rev. Lett.},
  volume = {90},
  number = {7},
  pages = {077004},
  publisher = {American Physical Society},
  doi = {10.1103/PhysRevLett.90.077004},
  urldate = {2026-11-23}
}

@article{kenzelmann2008Coupled,
  title = {Coupled Superconducting and Magnetic Order in {{CeCoIn5}}},
  author = {Kenzelmann, M. and Str{\"a}ssle, T. and Niedermayer, C. and Sigrist, M. and Padmanabhan, B. and Zolliker, M. and Bianchi, A. D. and Movshovich, R. and Bauer, E. D. and Sarrao, J. L. and Thompson, J. D.},
  year = 2008,
  month = sep,
  journal = {Science},
  volume = {321},
  number = {5896},
  pages = {1652--1654},
  address = {New York, N.Y.},
  issn = {1095-9203},
  doi = {10.1126/science.1161818},
  langid = {english},
  pmid = {18719250}
}

@article{chen2024Coexistence,
  title = {Coexistence of Near-\$\textbraceleft{{E}}\textbraceright\_\textbraceleft{{F}}\textbraceright\$ {{Flat Band}} and {{Van Hove Singularity}} in a {{Two-Phase Superconductor}}},
  author = {Chen, Xuezhi and Wang, Le and Ishizuka, Jun and Zhang, Renjie and Nogaki, Kosuke and Cheng, Yiwei and Yang, Fazhi and Chen, Zhenhua and Zhu, Fangyuan and Liu, Zhengtai and Mei, Jiawei and Yanase, Youichi and Lv, Baiqing and Huang, Yaobo},
  year = 2024,
  month = jun,
  journal = {Phys. Rev. X},
  volume = {14},
  number = {2},
  pages = {021048},
  publisher = {American Physical Society},
  doi = {10.1103/PhysRevX.14.021048},
  urldate = {2026-11-23}
}

@article{ishizuka2024Correlationinduced,
  title = {Correlation-Induced {{Fermi}} Surface Evolution and Topological Crystalline Superconductivity in \$\textbraceleft\textbackslash mathrm\textbraceleft{{CeRh}}\textbraceright\textbraceright\_\textbraceleft 2\textbraceright\textbraceleft\textbackslash mathrm\textbraceleft{{As}}\textbraceright\textbraceright\_\textbraceleft 2\textbraceright\$},
  author = {Ishizuka, Jun and Nogaki, Kosuke and Sigrist, Manfred and Yanase, Youichi},
  year = 2024,
  month = oct,
  journal = {Phys. Rev. B},
  volume = {110},
  number = {14},
  pages = {L140505},
  publisher = {American Physical Society},
  doi = {10.1103/PhysRevB.110.L140505},
  urldate = {2026-11-23}
}

@article{kusunose2022Generalization,
  title = {Generalization of Microscopic Multipoles and Cross-Correlated Phenomena by Their Orderings},
  author = {Kusunose, Hiroaki and Hayami, Satoru},
  year = 2022,
  month = nov,
  journal = {J. Phys.: Condens. Matter},
  volume = {34},
  number = {46},
  pages = {464002},
  issn = {0953-8984, 1361-648X},
  doi = {10.1088/1361-648X/ac9209},
  urldate = {2026-11-24}
}

@article{hayami2018Classification,
  title = {Classification of Atomic-Scale Multipoles under Crystallographic Point Groups and Application to Linear Response Tensors},
  author = {Hayami, Satoru and Yatsushiro, Megumi and Yanagi, Yuki and Kusunose, Hiroaki},
  year = 2018,
  month = oct,
  journal = {Phys. Rev. B},
  volume = {98},
  number = {16},
  pages = {165110},
  publisher = {American Physical Society},
  doi = {10.1103/PhysRevB.98.165110},
  urldate = {2026-11-24}
}

@article{maruyama2012Locally,
  title = {Locally {{Non}}-Centrosymmetric {{Superconductivity}} in {{Multilayer Systems}}},
  author = {Maruyama, Daisuke and Sigrist, Manfred and Yanase, Youichi},
  year = 2012,
  month = mar,
  journal = {J. Phys. Soc. Jpn.},
  volume = {81},
  number = {3},
  pages = {034702},
  publisher = {The Physical Society of Japan},
  issn = {0031-9015},
  doi = {10.1143/JPSJ.81.034702},
  urldate = {2026-11-24}
}

@article{szabo2024Superconductivityinduced,
  title = {Superconductivity-Induced Improper Orders in Nonsymmorphic Systems},
  author = {Szab{\'o}, Andr{\'a}s L. and Ramires, Aline},
  year = 2024,
  month = nov,
  journal = {Phys. Rev. B},
  volume = {110},
  number = {18},
  pages = {L180503},
  publisher = {American Physical Society},
  doi = {10.1103/PhysRevB.110.L180503},
  urldate = {2026-11-24}
}

@article{chen2015Electron,
  title = {Electron Pairing in the Presence of Incipient Bands in Iron-Based Superconductors},
  author = {Chen, Xiao and Maiti, S. and Linscheid, A. and Hirschfeld, P. J.},
  year = 2015,
  month = dec,
  journal = {Phys. Rev. B},
  volume = {92},
  number = {22},
  pages = {224514},
  publisher = {American Physical Society},
  doi = {10.1103/PhysRevB.92.224514},
  urldate = {2026-11-26}
}

@misc{lee2026Reentrant,
  title = {Reentrant Superconductivity Enabled by Spin-Orbit Coupling: {{Application}} to {UTe$_2$}},
  shorttitle = {Reentrant Superconductivity Enabled by Spin-Orbit Coupling},
  author = {Lee, Changhee and Hackner, Nico A. and Agterberg, Daniel F. and Brydon, P. M. R.},
  year = 2026,
  month = jun,
  number = {arXiv:2606.23638},
  eprint = {2606.23638},
  primaryclass = {cond-mat.supr-con},
  publisher = {arXiv},
  doi = {10.48550/arXiv.2606.23638},
  urldate = {2026-11-29},
  archiveprefix = {arXiv}
}

@article{watanabe2024Magnetica,
  title = {Magnetic Parity Violation and Parity-Time-Reversal-Symmetric Magnets},
  author = {Watanabe, Hikaru and Yanase, Youichi},
  year = 2024,
  month = jun,
  journal = {J. Phys.: Condens. Matter},
  volume = {36},
  number = {37},
  pages = {373001},
  publisher = {IOP Publishing},
  issn = {0953-8984},
  doi = {10.1088/1361-648X/ad52dd},
  urldate = {2026-11-30},
  langid = {english}
}

@misc{ogata2026Incommensurate,
  title = {Incommensurate Modulation with {$Q=0$} {{A}}-Type {{Antiferromagnetic Order}} in {CeRh$_2$As$_2$} Revealed by {{NQR}} Studies},
  author = {Ogata, Shiki and Kitagawa, Shunsaku and Ishida, Kenji and Brando, Manuel and Hassinger, Elena and Geibel, Christoph and Khim, Seunghyun},
  year = 2026,
  month = jul,
  number = {arXiv:2607.18686},
  eprint = {2607.18686},
  primaryclass = {cond-mat.supr-con},
  publisher = {arXiv},
  doi = {10.48550/arXiv.2607.18686},
  urldate = {2026-11-30},
  archiveprefix = {arXiv}
}

@article{numa2026Multipolar,
  title = {Multipolar Fluctuations from Localized \$4f\$ Electrons in \$\textbraceleft\textbackslash mathrm\textbraceleft{{CeRh}}\textbraceright\textbraceright\_\textbraceleft 2\textbraceright\textbraceleft\textbackslash mathrm\textbraceleft{{As}}\textbraceright\textbraceright\_\textbraceleft 2\textbraceright\$},
  author = {Numa, Koki and Matsuda, Eri and Kirikoshi, Akimitsu and Otsuki, Junya},
  year = 2026,
  month = mar,
  journal = {Phys. Rev. B},
  volume = {113},
  number = {11},
  pages = {115141},
  publisher = {American Physical Society},
  doi = {10.1103/nw88-plgx},
  urldate = {2026-12-01}
}

@misc{hackner2026Multiorbital,
  title = {Multiorbital Periodic {{Anderson}} Model for {{CeRh2As2}}},
  author = {Hackner, Nico A. and Lee, Changhee and Brydon, P. M. R.},
  year = 2026,
  month = sep,
  number = {arXiv:2609.31001},
  eprint = {2609.31001},
  primaryclass = {cond-mat.str-el},
  publisher = {arXiv},
  doi = {10.48550/arXiv.2609.31001},
  urldate = {2026-12-01},
  archiveprefix = {arXiv}
}

@article{hafner2022Possible,
  title = {Possible {{Quadrupole Density Wave}} in the {{Superconducting Kondo Lattice}} \$\textbraceleft\textbackslash mathrm\textbraceleft{{CeRh}}\textbraceright\textbraceright\_\textbraceleft 2\textbraceright\textbraceleft\textbackslash mathrm\textbraceleft{{As}}\textbraceright\textbraceright\_\textbraceleft 2\textbraceright\$},
  author = {Hafner, D. and Khanenko, P. and Eljaouhari, E.-O. and K{\"u}chler, R. and Banda, J. and Bannor, N. and L{\"u}hmann, T. and Landaeta, J. F. and Mishra, S. and Sheikin, I. and Hassinger, E. and Khim, S. and Geibel, C. and Zwicknagl, G. and Brando, M.},
  year = 2022,
  month = feb,
  journal = {Phys. Rev. X},
  volume = {12},
  number = {1},
  pages = {011023},
  publisher = {American Physical Society},
  doi = {10.1103/PhysRevX.12.011023},
  urldate = {2026-12-01}
}

@article{chen2024QuasiTwoDimensional,
  title = {Quasi-{{Two-Dimensional Antiferromagnetic Spin Fluctuations}} in the {{Spin-Triplet Superconductor Candidate}} \$\textbraceleft\textbackslash mathrm\textbraceleft{{CeRh}}\textbraceright\textbraceright\_\textbraceleft 2\textbraceright\textbraceleft\textbackslash mathrm\textbraceleft{{As}}\textbraceright\textbraceright\_\textbraceleft 2\textbraceright\$},
  author = {Chen, Tong and Siddiquee, Hasan and Xu, Qiaozhi and Rehfuss, Zack and Gao, Shiyuan and Lygouras, Chris and Drouin, Jack and Morano, Vincent and Avers, Keenan E. and Schmitt, Christopher J. and Podlesnyak, Andrey and Paglione, Johnpierre and Ran, Sheng and Song, Yu and Broholm, Collin},
  year = 2024,
  month = dec,
  journal = {Phys. Rev. Lett.},
  volume = {133},
  number = {26},
  pages = {266505},
  publisher = {American Physical Society},
  doi = {10.1103/PhysRevLett.133.266505},
  urldate = {2026-12-01}
}

@article{jakubczyk2026Composite,
  title = {Composite Superconducting Orders and Magnetism in \$\textbraceleft\textbackslash mathrm\textbraceleft{{CeRh}}\textbraceright\textbraceright\_\textbraceleft 2\textbraceright\textbraceleft\textbackslash mathrm\textbraceleft{{As}}\textbraceright\textbraceright\_\textbraceleft 2\textbraceright\$},
  author = {Jakubczyk, Fabian and Link, Julia M. and Timm, Carsten},
  year = 2026,
  month = jun,
  journal = {Phys. Rev. Res.},
  volume = {8},
  number = {2},
  pages = {023363},
  publisher = {American Physical Society},
  doi = {10.1103/6mqr-7fzj},
  urldate = {2026-12-01}
}

@article{saxena2000Superconductivity,
  title = {Superconductivity on the Border of Itinerant-Electron Ferromagnetism in {{UGe2}}},
  author = {Saxena, S. S. and Agarwal, P. and Ahilan, K. and Grosche, F. M. and Haselwimmer, R. K. W. and Steiner, M. J. and Pugh, E. and Walker, I. R. and Julian, S. R. and Monthoux, P. and Lonzarich, G. G. and Huxley, A. and Sheikin, I. and Braithwaite, D. and Flouquet, J.},
  year = 2000,
  month = aug,
  journal = {Nature},
  volume = {406},
  number = {6796},
  pages = {587--592},
  publisher = {Nature Publishing Group},
  issn = {1476-4687},
  doi = {10.1038/35020500},
  urldate = {2026-12-01},
  copyright = {2000 Macmillan Magazines Ltd.},
  langid = {english}
}

@article{aoki2001Coexistence,
  title = {Coexistence of Superconductivity and Ferromagnetism in {{URhGe}}},
  author = {Aoki, Dai and Huxley, Andrew and Ressouche, Eric and Braithwaite, Daniel and Flouquet, Jacques and Brison, Jean-Pascal and Lhotel, Elsa and Paulsen, Carley},
  year = 2001,
  month = oct,
  journal = {Nature},
  volume = {413},
  number = {6856},
  pages = {613--616},
  publisher = {Nature Publishing Group},
  issn = {1476-4687},
  doi = {10.1038/35098048},
  urldate = {2026-12-01},
  copyright = {2001 Macmillan Magazines Ltd.},
  langid = {english}
}

@article{huy2007Superconductivity,
  title = {Superconductivity on the {{Border}} of {{Weak Itinerant Ferromagnetism}} in {{UCoGe}}},
  author = {Huy, N. T. and Gasparini, A. and {de Nijs}, D. E. and Huang, Y. and Klaasse, J. C. P. and Gortenmulder, T. and {de Visser}, A. and Hamann, A. and G{\"o}rlach, T. and v. L{\"o}hneysen, H.},
  year = 2007,
  month = aug,
  journal = {Phys. Rev. Lett.},
  volume = {99},
  number = {6},
  pages = {067006},
  publisher = {American Physical Society},
  doi = {10.1103/PhysRevLett.99.067006},
  urldate = {2026-12-01}
}

@article{nogaki2024Fieldinduced,
  title = {Field-Induced Superconductivity Mediated by Odd-Parity Multipole Fluctuation},
  author = {Nogaki, Kosuke and Yanase, Youichi},
  year = 2024,
  month = nov,
  journal = {Phys. Rev. B},
  volume = {110},
  number = {18},
  pages = {184501},
  publisher = {American Physical Society},
  doi = {10.1103/PhysRevB.110.184501},
  urldate = {2026-12-02}
}

@article{young2015Dirac,
  title = {Dirac {{Semimetals}} in {{Two Dimensions}}},
  author = {Young, Steve M. and Kane, Charles L.},
  year = 2015,
  month = sep,
  journal = {Phys. Rev. Lett.},
  volume = {115},
  number = {12},
  pages = {126803},
  publisher = {American Physical Society},
  doi = {10.1103/PhysRevLett.115.126803},
  urldate = {2026-12-02}
}

@article{smejkal2017Electric,
  title = {Electric {{Control}} of {{Dirac Quasiparticles}} by {{Spin-Orbit Torque}} in an {{Antiferromagnet}}},
  author = {{\v S}mejkal, L. and {\v Z}elezn{\'y}, J. and Sinova, J. and Jungwirth, T.},
  year = 2017,
  month = mar,
  journal = {Phys. Rev. Lett.},
  volume = {118},
  number = {10},
  pages = {106402},
  publisher = {American Physical Society},
  doi = {10.1103/PhysRevLett.118.106402},
  urldate = {2026-12-02}
}

@article{sato2001Stronga,
  title = {Strong Coupling between Local Moments and Superconducting `Heavy' Electrons in {{UPd2Al3}}},
  author = {Sato, N. K. and Aso, N. and Miyake, K. and Shiina, R. and Thalmeier, P. and Varelogiannis, G. and Geibel, C. and Steglich, F. and Fulde, P. and Komatsubara, T.},
  year = 2001,
  month = mar,
  journal = {Nature},
  volume = {410},
  number = {6826},
  pages = {340--343},
  publisher = {Nature Publishing Group},
  issn = {1476-4687},
  doi = {10.1038/35066519},
  urldate = {2026-12-03},
  copyright = {2001 Macmillan Magazines Ltd.},
  langid = {english}
}

@article{machida1980Theory,
  title = {Theory of Antiferromagnetic Superconductors},
  author = {Machida, Kazushige and Nokura, Kazuo and Matsubara, Takeo},
  year = 1980,
  month = sep,
  journal = {Phys. Rev. B},
  volume = {22},
  number = {5},
  pages = {2307--2317},
  publisher = {American Physical Society},
  doi = {10.1103/PhysRevB.22.2307},
  urldate = {2026-12-03}
}

@article{bulaevskii1985Coexistence,
  title = {Coexistence of Superconductivity and Magnetism Theoretical Predictions and Experimental Results},
  author = {Bulaevskii, L.N. and Buzdin, A.I. and Kuli{\'c}, M.L. and Panjukov, S.V.},
  year = 1985,
  month = jan,
  journal = {Advances in Physics},
  volume = {34},
  number = {2},
  pages = {175--261},
  publisher = {Taylor \& Francis},
  issn = {0001-8732},
  doi = {10.1080/00018738500101741},
  urldate = {2026-12-03}
}

@misc{ogata2026HighField,
  title = {High-Field Odd-Parity Superconductivity
         in the Locally Noncentrosymmetric
         Superconductor {CeRh$_2$As$_2$}},
  author = {Ogata, Shiki and Yamada, Takuto and Kitagawa, Shunsaku and Ishida, Kenji and Brando, Manuel and Hassinger, Elena and Geibel, Christoph and Khim, Seunghyun},
  year = 2026,
  month = dec,
  number = {arXiv:2612.12788},
  eprint = {2612.12788},
  primaryclass = {cond-mat.supr-con},
  publisher = {arXiv},
  doi = {10.48550/arXiv.2612.12788},
  urldate = {2026-12-09},
  archiveprefix = {arXiv}
}
\end{document}